\documentclass[pra,reprint,floatfix,nofootinbib,superscriptaddress,twocolumn,10pt]{revtex4-2}
\usepackage[T1]{fontenc}
\usepackage[utf8]{inputenc}
\usepackage{graphics}
\usepackage{dcolumn}
\usepackage{amsmath,amssymb,amsfonts, amsthm}
\usepackage{newtxtext}
\usepackage{tcolorbox}
\tcbuselibrary{skins, breakable}
\usepackage{xcolor}
\definecolor{resultblue}{RGB}{30,90,160}

\usepackage{latexsym,verbatim}
\usepackage{bm,dsfont}
\usepackage{ulem}
\usepackage{overpic}
\usepackage[breaklinks=true,colorlinks,citecolor=resultblue,linkcolor=resultblue,urlcolor=resultblue]{hyperref}
\usepackage{xurl}
\usepackage{array}

\usepackage{nicefrac}
\usepackage{pifont}
\usepackage{tikz}

\newtheorem{proposition}{Proposition}
\newtheorem{corollary}{Corollary}

\usepackage{braket}

\newcommand{\Tr}{\operatorname{Tr}}
\newcommand{\Trs}{\operatorname{Tr}_{\mathrm{s}}} 
\newcommand{\Dens}{\mathsf{D}}                    
\newcommand{\Gtar}{G_{\mathrm{tar}}}              
\newcommand{\E}{\operatorname{\mathbb{E}}}

\newtcolorbox{resultbox}{
  enhanced,
  colback=white,
  colframe=black!40,
  arc=4pt,
  boxrule=0.6pt,
  borderline north={1.8pt}{0pt}{black!60},
  left=8pt, right=8pt, top=5pt, bottom=5pt,
  boxsep=0pt
}

\begin{document}

\setcounter{secnumdepth}{2}
\setlength{\parskip}{0.1pt}

\title{
Exact transfer fidelity laws for well-formed quantum states under iid noise
}

\author{Roberto Menta}
\email{roberto.menta@sns.it}
\affiliation{NEST, Scuola Normale Superiore, I-56127 Pisa, Italy}
\affiliation{Planckian srl, I-56127 Pisa, Italy}
\affiliation{Massachusetts Institute of Technology, Cambridge, MA 02139, USA}
\author{Francesco Caravelli}
\affiliation{Theoretical Division (T-4), Los Alamos National Laboratory, Los Alamos, NM 87544, USA}
\affiliation{Planckian srl, I-56127 Pisa, Italy}
\author{Vittorio Giovannetti}
\affiliation{NEST, Scuola Normale Superiore, I-56127 Pisa, Italy}
\affiliation{Planckian srl, I-56127 Pisa, Italy}

\begin{abstract}
In a well-formed state, a single site in a lattice acts as an interface
that carries the logical qubit. The rest of the lattice forms a background
whose state depends only on the interface position. We use this structure
to derive exact fidelity laws under stroboscopic iid product noise and
show when measurements of individual shifts can bound the fidelity of
an entire transfer. The projected transfer fidelity is the probability
of passing a background check after every shift and a final test for
the input state. Its Haar average factors into the probability that the
background survives every shift and the average fidelity of the repeated
single-site logical channel. The projected and ordinary fidelities
coincide when leaked population cannot return. For background-incoherent
noise, a suitable Kraus representation sends each well-formed input
wholly into the well-formed subspace or its orthogonal complement for
each outcome. The projected fidelity then bounds the ordinary fidelity
from below, with a gap no larger than the probability of failing a
background check before the final shift. When all shifts also share
a local Bloch matrix with real, nonnegative eigenvalues, logical
Clifford twirling yields a lower bound on the Haar-averaged fidelity
of uninterrupted, untwirled transfer. The bound can be evaluated
from single-shift survival and fidelity measurements. For in-place
gate compilation by encoding-preserving
pulses with trace-preserving compression, the fidelity averaged over
logical inputs and independent Clifford frames depends only on the pulse
count and the round noise parameters.
\end{abstract}

\maketitle

\section{Introduction}
\label{sec:intro}
The physical realization of scalable quantum architectures depends crucially
on the ability to route and process quantum information efficiently across a
many-body device~\cite{Ladd2010, Preskill2018}. In conventional
circuit-based paradigms, state transfer is often achieved through sequences
of SWAP gates~\cite{MALEKI2021126870}. As the number of physical qubits
increases, such routing procedures introduce substantial control overhead,
accumulate operational errors, and exacerbate hardware constraints such as
wiring density, calibration complexity, and signal
crosstalk~\cite{Krantz2019, Gambetta2017}. These limitations have motivated
alternative architectures in which the intrinsic dynamics of interacting
quantum systems are used directly to move information across the
device~\cite{Bose2003, Christandl2004, Nikolopoulos2004, upadhyaya2026robustness, upadhyaya2026thermal}. In one-dimensional
spin chains, for example, suitably engineered interactions can mediate
coherent quantum state transfer, state-shift operations, and quantum cellular automaton dynamics~\cite{Lloyd_1993, benjamin_2000, Schumacher2004,
Bose2007SpinChains, Kay2010StateTransfer, Wojcik2005}.

In this work, we study a broad class of such protocols through
the notion of a well-formed quantum channel. A well-formed state is a
many-body configuration in which a single logical qubit occupies a local
dynamical interface. The states to its left and right are
determined by the interface position and are independent of the logical
state. The ideal evolution translates or manipulates the interface
coherently while preserving the well-formed structure. This formulation
abstracts away from a particular hardware implementation and retains
the common structure of many quantum computing devices. The relevant quantum
information occupies a low-dimensional logical subspace embedded inside a
high-dimensional many-body Hilbert space.

The first primitive considered in this paper is quantum state
transfer. In this setting, the ideal unitary acts as a spatial shift operator,
moving the logical qubit from an initial site to a target site along the
chain~\cite{Albanese2004, Apollaro2012}. The well-formed-state structure
allows us to track this process by a family of isometries, each embedding the
same input state at a different site. The second
primitive is in-place single-qubit gate compilation. Here the logical qubit
remains at a fixed site, but an arbitrary target gate is synthesized through a
sequence of applied control pulses. Qubit transfer and in-place
single-qubit gates are building blocks for universal quantum computation
in architectures that also support entangling gates between logical qubits~\cite{werner2026polynomial}.
Although transfer and compilation
are operationally distinct, both consist of repeated noisy operations acting
on the same compressed logical degree of freedom.

In ideal closed-system dynamics, these operations can be described by
unitary maps that preserve the well-formed manifold. In realistic devices,
however, environmental decoherence, control imperfections, leakage, and
crosstalk degrade the logical state during transfer or gate compilation~\cite{Breuer2007,
Palma1996}. Quantifying this degradation is essential for assessing the
viability of such architectures~\cite{Burgarth2005, Haselgrove2005}. Since
the effect of noise generally depends on the input state, single-state
fidelities provide only a partial characterization. We therefore use the
Haar-averaged fidelity as a state-independent benchmark, averaging uniformly
over all pure logical input states on the Bloch sphere~\cite{Nielsen2002,
Horodecki1999, Collins2006, Mele2024introductiontohaar}. This yields a
natural operational metric for comparing state transfer and gate compilation
within the same framework~\cite{Emerson2005, Dankert2009}.
A communication protocol can choose its encoding and use a decoder to
undo a known output rotation. Here the next processor operation expects
the qubit in a prescribed logical frame, so an uncorrected rotation
counts as a transfer error.

To model noise, we employ a stroboscopic framework in which each ideal
operation is interleaved with an independent completely positive
trace-preserving map~\cite{nielsen2010quantum}. Rather than solving a
continuous-time master equation~\cite{Lindblad1976, Gorini1976}, we
take $p$ to be the probability of applying the local fault
map at a given site in one round. For a chain of length $L$, the
probability of at least one such application is $q=1-(1-p)^L$. The well-formed-state structure
then permits an exact isometric compression of each noisy round to a
completely positive map on a two-dimensional logical Hilbert space.
The map loses trace when population leaves the well-formed block.
When the compressed faulty-round map is proportional to a depolarizing
channel, $\epsilon$ is the parameter of that channel on the normalized
surviving block.

For trace-preserving compression, independent logical
Clifford frames make the averaged faulty round depolarizing, as
occurs for dephasing on computational-basis backgrounds. The
fidelity after $n$ shifts, averaged over inputs and frames, is then
$[1+(1-q\epsilon)^n]/2$. This has the form of the qubit
randomized-benchmarking decay~\cite{Magesan2011, Magesan2012}, with
per-round average infidelity $q\epsilon/2$. For gate compilation with
$r$ encoding-preserving pulses and independent logical twirling,
the same expression holds with $n$ replaced by $r$ under trace
preservation. For the independent product noise
considered here, the full compressed round factors into the background
survival and the local logical channel. With trace preservation and
twirling, the product $q\epsilon$ is determined by the local fault channel
and obeys $q\epsilon\leq 4p/3$.

In the presence of leakage, the frame-averaged
compressed faulty round is still proportional to a depolarizing channel. For positive survival, the super-operator trace of the normalized
surviving map determines $\epsilon$~\cite{Horodecki1999, Nielsen2002, Emerson2005, Dankert2009}.
For compilation at a fixed site, independent twirling makes the projected
average fidelity independent of the target gate and its decomposition at
a given pulse count and round noise. This also holds for the unprojected
protocol under trace preservation or no return.

With projection after each round, the average transfer fidelity factors
into the cumulative survival probability of the background and the
average fidelity of the repeated local logical channel. This allows for
position-dependent survival along the trajectory.
We compute the compressed maps for depolarizing, bit-flip, dephasing, and
amplitude-damping faults. In the amplitude-damping example the survival
probability depends on the number of excited background sites. The
projected fidelity equals the unprojected fidelity when leaked population
cannot return.
For background-incoherent noise, each outcome in a
suitable Kraus representation sends a well-formed input wholly into
one of the two subspaces, the well-formed block or its orthogonal
complement. The projected fidelity then gives a lower bound on the
unprojected fidelity, with a gap at most the weight discarded
by projection in the first $n-1$ rounds
(Proposition~\ref{prop:no-return-bound}). The four microscopic examples
above satisfy this condition for computational-basis product backgrounds.

We first define the well-formed manifold and the shift dynamics and
introduce the stroboscopic noise model. We then derive the transfer
fidelity by Haar integration and give a separate derivation for
depolarizing compression via the Choi--Jamio\l kowski isomorphism in
Appendix~\ref{sec:choi-fidelity}. We extend the analysis to in-place
gate compilation and discuss how to interpret the noise parameters for
several experimental platforms.

\section{Well-formed states formalism}
\label{sec:model}

\begin{figure}[t]
\centering
\begin{overpic}[width=\columnwidth]{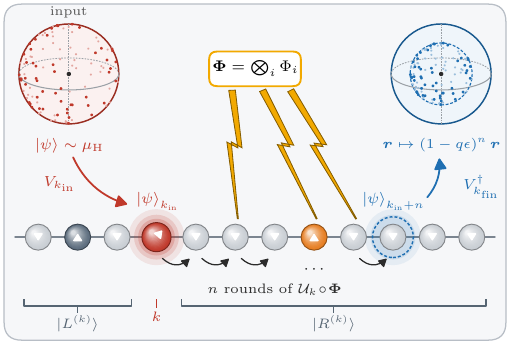}
  \put(86.5,64.5){\makebox[0pt][c]{%
    \resizebox{.189\columnwidth}{!}{\fontencoding{OT1}\fontfamily{cmr}\fontsize{6}{7}\selectfont logical output}}}
  \put(86.4,41.6){\makebox(0,0){\tiny frame average}}
\end{overpic}
\caption{\textbf{Haar-averaged fidelity of well-formed-state transfer}. A logical input state
$\ket{\psi}$, sampled from the Haar measure $\mu_{\rm H}$ (left Bloch sphere),
is embedded at interface site $k_{\rm in}$ by the isometry $V_{k_{\rm in}}$.
At interface position $k$, the left and right domains $\ket{L^{(k)}}$ and
$\ket{R^{(k)}}$ form the $\psi$-independent background $\ket{B^{(k)}}$.
Each of the $n$ rounds applies iid noise $\bm{\Phi}=\bigotimes_i\Phi_i$
(bolts) followed by the shift $\mathcal{U}_k$ from site $k$ to $k+1$.
The orange site illustrates a background fault that can cause leakage.
At $k_{\rm fin}=k_{\rm in}+n$, the output density operator is compressed
by $\mathcal V^\dagger_{k_{\rm fin}}$, induced by the $V^\dagger_{k_{\rm fin}}$
shown in the diagram (right Bloch sphere). The dashed sphere illustrates the separate case of
trace-preserving compression with independent logical Clifford frames.
The frame-averaged Bloch vector is then multiplied by
$(1-q\epsilon)^n$ [Eq.~\eqref{eq:Fbar-closed}]. Averaging the sample fidelity over $\mu_{\rm H}$ gives
$\bar{\mathcal{F}}^{[n]}_{k_{\rm in}}$ in Eq.~\eqref{eq:Haar-average}.}
\label{fig:spin-channel}
\end{figure}

We consider the propagation of quantum information through a one-dimensional
lattice of $L$ sites with Hilbert space $\mathcal H=\bigotimes_{i=1}^L\mathbb C^d$.
Tensor factors are restored to lattice order when the interface site is
written separately from its background.
As illustrated in Fig.~\ref{fig:spin-channel}, in the absence of noise, at each discrete time step, the many-body system is assumed to be partitioned into a moving interface at site $k$, which carries the logical state
$\ket{\psi} 
\in \mathcal{H}_{\rm log} \cong \mathbb{C}^d$,
and a background state $\ket{B^{(k)}} \in \bigotimes_{i\neq k} \mathbb{C}^d$ that is independent of $\ket{\psi}$, i.e.
\begin{equation}
\label{eq:well-formed-pure}
    \ket{\Psi(\psi); k} := \ket{\psi}_k \otimes \ket{B^{(k)}}.
\end{equation}
We call such a vector a \textit{well-formed state} (WFS) at spatial coordinate $k$.
This occurs for instance in several types of architectures with global control, where the background acts as a rigid vacuum or boundary condition that keeps the state localized at the interface. External pulses then move the quantum information through this otherwise inert medium. This differs from conventional spin-chain communication protocols~\cite{Bose2007SpinChains,Kay2010StateTransfer}, in which inter-site interactions directly drive the transfer without external pulses.
In the explicit construction of Appendix~\ref{sec:example-global}, the background factorizes into left and right domains 
\begin{equation}
    \ket{B^{(k)}}=\ket{L^{(k)}}\otimes\ket{R^{(k)}},
\qquad\left\{
\begin{array}{l}
\ket{L^{(k)}}\in\bigotimes_{i=1}^{k-1}\mathbb{C}^d,\\\\
\ket{R^{(k)}}\in\bigotimes_{i=k+1}^{L}\mathbb{C}^d\;,
\end{array}\right. \label{leftandright}
\end{equation}
with $\ket{L^{(k)}}$ and $\ket{R^{(k)}}$ being product states. 
Such factorization, however, is not required in general: the background may contain coherence and entanglement both within and between the left and right domains. Furthermore, $\ket{B^{(k)}}$ may depend on $k$ in a nontrivial way: for instance, in the construction of Appendix~\ref{sec:example-global}, where the left domain consists of qubits in a N\'eel pattern, $\ket{L^{(k+1)}}$ is not obtained simply by appending one site to $\ket{L^{(k)}}$.

Mathematically, the WFS definition~\eqref{eq:well-formed-pure} naturally induces a family of linear isometries $V_k: \mathcal{H}_{\rm log} \to \mathcal{H}$, defined by 
\begin{equation}\label{def:isometries}
    V_k \ket{\psi} = \ket{\Psi(\psi); k},
\end{equation} which 
embed the $d$-dimensional logical space into the local physical subspace $\mathcal{H}_k \subset \mathcal{H}$ formed by the WFSs at spatial coordinate $k$,
\begin{equation}
    \mathcal{H}_k := \text{span} \big\{ V_k \ket{j} \big\}_{j=0}^{d-1} = \text{Image}(V_k).
\end{equation}
By construction, each spatial subspace $\mathcal{H}_k$ is isometrically isomorphic to the abstract logical Hilbert space $\mathcal{H}_{\rm log}$.
Throughout this work, \textit{logical} refers to the abstract
degree of freedom described by $\mathcal H_{\rm log}$. For $d=2$, the
isometry $V_k$ encodes the \textit{logical qubit} in the lattice so that
its state is carried by the physical qubit at the interface site $k$.
No error-correcting code is assumed.
For future reference, we also introduce the adjoint of $V_k$, which fulfils the
following identities:
\begin{eqnarray}\label{identitiesV_k}
 V_k^{\dagger}V_k=I_{\rm log},\qquad
 P_k:=V_kV_k^{\dagger}=I_k\otimes\Pi^{(k)},
\end{eqnarray}
where $P_k$ projects onto $\mathcal H_k$, $I_k$ is the identity operator
at the interface site, and
\begin{equation}
    \Pi^{(k)} :=
    |B^{(k)}\rangle\langle  B^{(k)}|, \label{defprojector}
\end{equation}
is the rank-one projector onto the background state $|B^{(k)}\rangle$.

As noted above, the ideal, noiseless transfer of a logical quantum state from site to site is governed by unitaries induced by global control pulses.
Specifically, we define $U_k \in \mathrm{U}(\mathcal{H})$ as the (possibly site-dependent) unitary evolution operator that moves a WFS at site $k\in\{1, \ldots, L-1\}$ to the corresponding WFS at site $k+1$,
\begin{eqnarray}
\label{eq:ideal-transfer}
   &&  U_k V_k = V_{k+1} \quad \Longrightarrow  \\&& \qquad U_k \ket{\Psi(\psi); k} = \ket{\Psi(\psi); k+1},\nonumber 
    \; \forall \ket{\psi} \in \mathcal{H}_{\rm log}.
\end{eqnarray}
According to the definition,  the restriction  of $U_k$ to the subspace $\mathcal{H}_k$ acts as a spatial translation of the interface, preserving the integrity of the background.
The transfer of information from site $k_{\rm in}$ to site $k_{\rm fin}>k_{\rm in}$
can therefore be obtained through an ordered sequence of the transformations~\eqref{eq:ideal-transfer}, i.e.
\begin{eqnarray}
\label{eq:ideal-transfe_form_kin_to_kfin}
&&U^{[k_{\rm fin}-k_{\rm in}]}_{k_{\rm in}} V_{k_{\rm in}} = V_{k_{\rm fin}} \quad \Longrightarrow  \\ \nonumber 
&& \quad \qquad U^{[k_{\rm fin}-k_{\rm in}]}_{k_{\rm in}}  \ket{\Psi(\psi); k_{\rm in}} = \ket{\Psi(\psi); k_{\rm fin}},
\end{eqnarray}
where the nonempty products are
\begin{eqnarray}\label{def:calun_k}
U^{[n]}_k &:=& U_{k+n-1}\cdots U_{k+1}U_k,
    \qquad 1\leq n\leq L-k.
\end{eqnarray}
We set $U^{[0]}_k=I_{\mathcal H}$ for every site $k$.
Notice that the action of the unitaries $U_k$ on state vectors of the lattice that are not WFSs is not specified by~\eqref{eq:ideal-transfer}.
In {\it noiseless} dynamics, this extension plays no role,
since the state never leaves
the well-formed subspaces. However, in the presence of leakage, later applications of the intertwining maps act on configurations which may not be proper WFSs, so the extension of $U_k$ to the
orthogonal complement of $\mathcal{H}_k$ can affect leak-and-return amplitudes. The composition of compressed round maps is exact when each round
preserves its well-formed block (Sec.~\ref{sec:explicit-computation}) or
when leakage is absorbing. Applying a non-normalized projection onto the
instantaneous well-formed subspace after each round enforces the latter
condition for the projected dynamics. For background-incoherent noise the projected laws bound the exact fidelity from below for any extension of the $U_k$ (Proposition~\ref{prop:no-return-bound}).

\section{Noise model}
\label{sec:noise-model}
We now formulate the explicit error model we employ to study the dissipative dynamics of the quantum channel, by lifting the state-vector formalism to the space of density operators (see Appendix~\ref{sec:notation}). In particular, we identify $\Dens(\mathcal H_k)$ with the set of lattice density
operators supported in the well-formed subspace $\mathcal H_k$. By construction, the density operators have the form
\begin{equation}\label{varrho1}
    \varrho_k = \rho_k \otimes \Pi^{(k)}, 
\end{equation}
with $\rho_k$ a density matrix of site $k$. 
Accordingly, we can write 
\begin{equation}
    \varrho_k = \mathcal V_k(\rho):=V_k\rho V_k^{\dagger}, \label{varrho}
\end{equation}
with $\rho\in \Dens(\mathcal{H}_{\rm log})$.
In the absence of noise, preparing the system in an initial well-formed density matrix $\varrho_{k_{{\rm in}}}\in \Dens(\mathcal{H}_{k_{\rm in}})$ at site $k_{\rm in}$ and applying $n = k_{\rm fin} - k_{\rm in}$ noiseless transfer cycles yield perfect transmission to the target spatial coordinate through unitary mapping.
\begin{equation}
\mathcal{U}^{[n]}_{k_{{\rm in}}}(\varrho_{k_{{\rm in}}}):=
U^{[n]}_{k_{{\rm in}}}(\varrho_{k_{{\rm in}}})U^{[n]\dagger}_{k_{{\rm in}}}=\varrho_{k_{{\rm fin}}}\in 
\Dens(\mathcal{H}_{k_{\rm fin}}).\label{free-evolution}
\end{equation}

To model the degradation of this information flow, we adopt a discrete, memoryless stroboscopic noise framework~\cite{nielsen2010quantum}. In this approach, non-unitary environmental interactions are interleaved with the ideal unitary shift. Specifically, we define the dynamical map for a single noisy operational step as the composition 
\begin{equation}\label{def_mappa_E}
    \mathcal{E}_k := \mathcal{U}_k \circ \bm{\Phi} , 
\end{equation}
 with $\mathcal{U}_k(\cdots):= U_k(\cdots) U_k^\dag$ the super-operator associated with the intertwining unitary~\eqref{eq:ideal-transfer}, and 
$\bm{\Phi}: \Dens(\mathcal{H}) \to \Dens(\mathcal{H})$ a completely positive, trace-preserving (CPTP) noise super-operator acting uniformly across the lattice prior to the spatial translation. We assume that the noise is independent and identically distributed (iid) across all spatial sites $L$, expressing $\bm{\Phi}$ as a product of local terms:
\begin{equation}
    \label{general-noise}
    \bm{\Phi} := \bigotimes_{i=1}^L \Phi_i \;, 
    \qquad 
    \Phi_i := (1-p){\cal I}_i  + p\,\Delta_i,
\end{equation}
with $\Phi_i$ acting on site $i$ as a convex combination of the identity
channel $\mathcal I_i$ and the CPTP fault map $\Delta_i$.
A fault denotes the selection of $\Delta_i$, with
probability $p\in(0,1]$, even when it leaves the state unchanged.
The value of $p$ refers to the chosen decomposition of $\Phi_i$. At $p=0$ the evolution is noiseless and the conditioning
on a fault is undefined. One family of fault maps used below for
qubits ($d=2$) is the Pauli channel
\begin{equation}
\label{eq:Pauli-faults}
\begin{aligned}
    \Delta_i(X) &:= \sum_{\alpha\in\{x,y,z\}}\lambda_\alpha
        \,\sigma^\alpha_i X\sigma^\alpha_i,\\
    &\lambda_\alpha\geq0,\qquad \sum_\alpha\lambda_\alpha=1,
\end{aligned}
\end{equation}
where $\sigma^{x}_i, \sigma^{y}_i, \sigma^{z}_i$ denote the standard Pauli generators on the $i$-th subsystem, corresponding to bit-flip, bit-phase-flip, and phase-flip errors, respectively. The probability distribution $\{\lambda_\alpha\}$ determines the noise asymmetry; for example, the symmetric depolarizing channel is recovered when $\lambda_\alpha = 1/3$ for all $\alpha$.

For $p>0$, the tensor product in Eq.~\eqref{general-noise} separates
into fault-free and conditional faulty-round contributions,
\begin{eqnarray}
\label{eq:Phi-p-expansion}
    \bm{\Phi} 
    &= &(1-q){\cal I} + q\bm{\Lambda},
\end{eqnarray}
where ${\cal I}:=\bigotimes_{i=1}^L {\cal I}_i$ is the identity transformation in the whole many-body system, and
\begin{equation}
    \label{eq:q-expansion}
    q := 1-(1-p)^L,
\end{equation}
is the probability that at least one site will undergo the
fault map in that round.
The super-operator $\bm{\Lambda}$ entering Eq.~\eqref{eq:Phi-p-expansion}
is defined as
\begin{equation}\label{defLAMBDA}
    \bm{\Lambda} := \sum_{\ell=1}^L 
    \frac{p^\ell(1-p)^{L-\ell}}{1-(1-p)^L}\,\Lambda(\ell) = 
    \sum_{\ell=1}^L 
    \frac{p^\ell(1-p)^{L-\ell}}{q}\,\Lambda(\ell),
\end{equation}
with $\Lambda(\ell)$ capturing the simultaneous action of exactly $\ell$ local errors that occur at distinct lattice sites. To count each  spatial error configuration exactly once, we write
them as sums over the $\binom{L}{\ell}$ {\it unordered} subsets $S$ of the lattice $[L]$ that contain $\ell$ elements:
\begin{align}
    \Lambda(\ell)
    &:= \sum_{\substack{S\subseteq [L]\\ |S|=\ell}} \Lambda_S,
    \label{eq:Lambdal}
    \\
    \Lambda_S
    &:= \bigotimes_{i=1}^L\Lambda_{S,i},
    \qquad \Lambda_{S,i}:=
    \begin{cases}
        \Delta_i, & i\in S,\\
        \mathcal I_i, & i\notin S.
    \end{cases}
    \label{eq:LambdaS}
\end{align}
for $\ell \in \{1,\ldots,L\}$. The local maps commute when extended to
distinct lattice sites, so summing over ordered tuples of distinct sites
would overcount each fault subset by a factor $\ell!$. The expansion in Eq.~\eqref{eq:Phi-p-expansion} follows by multiplying out
the tensor product in Eq.~\eqref{general-noise}.
We stress that the weight $p^\ell(1-p)^{L-\ell}/q$ in
Eq.~\eqref{defLAMBDA} is the probability of a specified fault subset
$S$ of size $\ell$, conditioned on at least one fault. There are
$\binom{L}{\ell}$ such subsets. Summing their weights over
$\ell=1,\ldots,L$ gives one by the binomial theorem. Thus
$\bm{\Lambda}$ is a convex combination of the CPTP maps $\Lambda_S$.

The propagation of an initial WFS density matrix  $\varrho_{k_{\rm in}}\in\Dens(\mathcal H_{k_{\rm in}})$ associated with the site $k_{\rm in}$ through the cumulative effect of $n\in \{1, \ldots,  L-k_{\rm in}\}$ repeated noise-and-transfer steps yields the final density operator:
\begin{equation}
    \label{eq:Uphi}
    {\varrho_{k_{{\rm in}}}}\quad  \longrightarrow \quad \mathcal{E}^{[n]}_{k_{\rm in}}(\varrho_{k_{{\rm in}}}),
\end{equation}
with \begin{eqnarray}
 \mathcal{E}^{[n]}_{k_{\rm in}}&:=&\mathcal{E}_{k_{\rm in}+n-1} \circ \cdots \circ \mathcal{E}_{k_{\rm in}+1}\circ
 \mathcal{E}_{k_{\rm in}}\nonumber  \\\label{eq:espilon_n}
 &=&\mathcal{U}^{[n]}_{k_{\rm in}}\circ
    \bm{\Phi}^{(n-1)}_{k_{\rm in}}\circ
    \cdots \circ\bm{\Phi}^{(0)}_{k_{\rm in}}, 
\end{eqnarray}
where $\mathcal U^{[-k]}_{k_{\rm in}}$ denotes conjugation by
$(U^{[k]}_{k_{\rm in}})^\dagger$ and we set
\begin{align}\label{eq:Phik-def}
    \bm{\Phi}^{(k)}_{k_{\rm in}}&:= \mathcal{U}^{[-k]}_{k_{\rm in}}
    \circ \bm{\Phi} \circ \mathcal{U}^{[k]}_{k_{\rm in}}= (1-q){\cal I} + q\bm{\Lambda}^{(k)}_{k_{\rm in}},\\
     \bm{\Lambda}^{(k)}_{k_{\rm in}}&:= \mathcal{U}^{[-k]}_{k_{\rm in}}
    \circ \bm{\Lambda} \circ \mathcal{U}^{[k]}_{k_{\rm in}}.\label{defLAMBDAk}
\end{align}
For zero rounds we set $\mathcal E_{k_{\rm in}}^{[0]}=\mathcal I$, but in general
the noise can move population outside the current well-formed subspace $\mathcal H_{k_{\rm fin}}$, where $k_{\rm fin}=k_{\rm in}+n$.

Grouping the histories in Eq.~\eqref{eq:espilon_n} by the
number of faulty rounds gives the exact binomial expansion
\begin{eqnarray}
    \mathcal{E}^{[n]}_{k_{\rm in}} 
      \label{eq:Uphi-n-q}
&=& \sum_{m=0}^{n} q^m(1-q)^{n-m} \;\mathcal{E}^{[n|m]}_{k_{\rm in}},
\end{eqnarray}
with $\mathcal{E}^{[n|m]}_{k_{\rm in}}$ the sum of the CPTP maps
associated with the ordered histories containing exactly $m$ faulty rounds, i.e.
\begin{equation}
    \mathcal{E}^{[n|m]}_{k_{\rm in}}    \label{eq:Uphi-n|m-q}
    :=\sum_{k_m> \cdots >k_1\geq 0}^{n-1}
     \mathcal{U}^{[n]}_{k_{\rm in}}\circ
    \bm{\Lambda}^{(k_m)}_{k_{\rm in}}\circ
    \cdots \circ\bm{\Lambda}^{(k_1)}_{k_{\rm in}}.
\end{equation}
The sector maps themselves depend on $p$ through
$\bm{\Lambda}$ in Eq.~\eqref{defLAMBDA}. The sum runs over all $\binom{n}{m}$ strictly ordered temporal configurations of the  error insertions. Each integer index $k_i$ denotes the number of coherent spatial unitary shifts ($\mathcal{U}$) applied before the $i$-th error insertion ($\bm{\Lambda}$). For the $m=0$ sector, the inner sum contains only the empty history, without insertions, naturally reducing the term to the noiseless unitary trajectory~\eqref{free-evolution},
\begin{eqnarray}\label{identitym0}
   \mathcal{E}^{[n|0]}_{k_{\rm in}} = \mathcal{U}^{[n]}_{k_{{\rm in}}},
   \end{eqnarray}
and contributes to
$\mathcal{E}^{[n]}_{k_{\rm in}}$
weighted by the probability $(1-q)^n$ that every round is fault-free.

\section{Transfer fidelity}
\label{sec:haar-avg}

To characterize the dissipative dynamics of the quantum information flow, we evaluate the fidelity between the ideal,
noiselessly translated state $U^{[n]}_{k_{\rm in}}|\Psi\rangle$ of a generic  pure WFS  
\begin{equation}\label{defPSI}
    |\Psi\rangle\equiv\ket{\Psi(\psi); k_{\rm in}}=\ket{\psi}_{k_{\rm in}} \otimes \ket{B^{({k_{\rm in}})}} =V_{k_{\rm in}}\ket{\psi},
\end{equation}
at site $k_{\rm in}$ and the actual noisy output state $\mathcal{E}^{[n]}_{k_{\rm in}}(|\Psi\rangle\langle \Psi|)$,
\begin{eqnarray}
    \mathcal{F}^{[n]}_{k_{\rm in}}(\Psi) \nonumber
    &=& \langle \Psi|U^{[n]\dag}_{k_{\rm in}}\, \mathcal{E}^{[n]}_{k_{\rm in}}(|\Psi\rangle\langle \Psi|)\,U^{[n]}_{k_{\rm in}}|\Psi\rangle\\
    &=& \langle \Psi|\mathcal{J}^{[n]}_{k_{\rm in}}(|\Psi\rangle\langle \Psi|)|\Psi\rangle
   \label{eq:fidelity-effective}.
\end{eqnarray}
In the last equation, we defined
the \textit{mesoscopic pulled-back map} over the entire $n$-step protocol as:
\begin{equation}\label{defdij}
    \mathcal{J}^{[n]}_{k_{\rm in}} := \mathcal{U}^{[-n]}_{k_{\rm in}} \circ \mathcal{E}^{[n]}_{k_{\rm in}}
    = \bm{\Phi}^{(n-1)}_{k_{\rm in}}\circ
    \cdots \circ\bm{\Phi}^{(0)}_{k_{\rm in}}.
\end{equation}
Using Eqs.~\eqref{eq:Uphi-n-q} and 
~\eqref{eq:Uphi-n|m-q}, the map $\mathcal{J}^{[n]}_{k_{\rm in}}$ admits the following binomial decomposition:
\begin{equation}
\label{eq:Jn-q}
    \mathcal{J}^{[n]}_{k_{\rm in}} 
    = \sum_{m=0}^{n} q^m(1-q)^{n-m}\,\mathcal{J}^{[n|m]}_{k_{\rm in}},
\end{equation}
with 
\begin{eqnarray}
\label{eq:Jn-m-q}
    \mathcal{J}^{[n|m]}_{k_{\rm in}}  
    &:=&\mathcal{U}^{[-n]}_{k_{\rm in}} \circ \mathcal{E}^{[n|m]}_{k_{\rm in}}
    \\
     &=& 
    \sum_{k_m> \cdots >k_1\geq 0}^{n-1} 
    \bm{\Lambda}^{(k_m)}_{k_{\rm in}}\circ
    \cdots\circ\bm{\Lambda}^{(k_1)}_{k_{\rm in}},\nonumber 
\end{eqnarray}
the super-operator that isolates the collective contribution of the exact $m$-error sector, defined as the temporal sum over all $m$-ordered error insertions.
From Eq.~\eqref{identitym0} it follows that for the boundary case $m=0$, the sum reduces to the identity super-operator, 
 \begin{equation}\mathcal{J}^{[n|0]}_{k_{\rm in}}  = \mathcal{I},\end{equation} guaranteeing that $ \mathcal{F}^{[n]}_{k_{\rm in}}(\Psi)  = 1$ in the noiseless limit ($q \to 0$).

\subsection{Isometric compression to the logical subspace}
\label{sec:reduction}

While the map $\mathcal{J}^{[n]}_{k_{\rm in}}$ operates on the whole $d^L$-dimensional
 Hilbert space $\mathcal{H}$, only its action between well-formed inputs and outputs
enters the fidelity.
This follows from the isometric connection~\eqref{def:isometries} and the definition of a WFS in Eq.~\eqref{eq:well-formed-pure}, which together allow us to rewrite Eq.~\eqref{eq:fidelity-effective} as
\begin{eqnarray}
    \mathcal{F}^{[n]}_{k_{\rm in}}(\Psi) = \mathcal{F}^{[n]}_{k_{\rm in}}(\psi):=
   \langle \psi|\mathcal{J}^{[n]}_{V_{k_{\rm in}}}(|\psi\rangle\langle \psi|)|\psi\rangle\,
   \label{eq:fidelity-block},
\end{eqnarray}
where now $\ket{\psi}$ is the vector in the logical space $\mathcal{H}_{\rm log}$ associated with $|\Psi\rangle$ (see Eq.~\eqref{defPSI}), and $\mathcal{J}^{[n]}_{V_{k_{\rm in}}}$ is the {\it isometrically compressed map} on $\mathcal L(\mathcal H_{\rm log})$,
defined as
\begin{equation}
\label{eq:isometric-compression}
    \mathcal{J}^{[n]}_{V_{k_{\rm in}}}
    := 
    {\mathcal V}^\dag_{k_{\rm in}} \circ \mathcal{J}^{[n]}_{k_{\rm in}}
    \circ  {\mathcal V}_{k_{\rm in}},
\end{equation}
where ${\mathcal V}_{k}$ is the conjugation of the isometry $V_{k}$ introduced in Eq.~\eqref{varrho}  and  ${\mathcal V^{\dag}_{k}}$ its left inverse, i.e. 
 \begin{eqnarray}   \label{leftinverse}
    {\mathcal V^{\dag}_{k}}\circ {\mathcal V_{k}}&=&{\mathcal{I}}_{\rm log},
\end{eqnarray}
where $\mathcal I_{\rm log}$ is the identity channel on the logical space.
Explicitly, for $X\in\mathcal L(\mathcal H)$, the map first projects
onto the well-formed block and then inverts the isometric embedding,
\begin{equation}
    \label{defNUdag}
    \mathcal V_k^\dagger(X):=V_k^\dagger P_k X P_k V_k .
\end{equation}
Here $P_k=V_k V_k^\dagger=I_k\otimes\Pi^{(k)}$ is the WFS projector
of Eq.~\eqref{identitiesV_k}. Since $P_k V_k=V_k$, the left-inverse
identity in Eq.~\eqref{leftinverse} follows. In super-operator form,
the projection is
\begin{align}
    \mathcal P^{(k)}(X)&:=P_k X P_k \nonumber\\
    &=\bra{B^{(k)}} X\ket{B^{(k)}}\otimes\Pi^{(k)},\label{defPIk}
\end{align}
where the matrix element is taken over the background factors.
Using $P_k^2=P_k$ and $V_k V_k^\dagger=P_k$ gives
\begin{align}
    \mathcal V_k^\dagger\circ\mathcal P^{(k)}
      &=\mathcal V_k^\dagger, \label{defNUdag1}\\
    \mathcal V_k\circ\mathcal V_k^\dagger
      &=\mathcal P^{(k)}. \label{rightproduct}
\end{align}
When the well-formed block is a proper subspace, $\mathcal P^{(k)}$
differs from the identity on the lattice.
The map $\mathcal J^{[n]}_{V_{k_{\rm in}}}$ is completely positive and
trace nonincreasing. Its trace deficit on a logical density operator is
\begin{equation}\label{tracedeficit}
    {\rm P}^{[n]}_{k_{\rm in}}(\rho)
    :=1-\Tr[{\mathcal J}^{[n]}_{V_{k_{\rm in}}}(\rho)].
\end{equation}
It equals the population outside the pulled-back well-formed block at the
final step and vanishes for the noiseless dynamics. Only the final
component in the target block contributes to the transfer fidelity.
Replacing the background projector with the background identity in
the overlap in Eq.~\eqref{eq:fidelity-effective} gives an upper bound
from the marginal of the pulled-back state at $k_{\rm in}$.
With $\Tr^{(k)}$ denoting the trace over all sites except $k$, this is
\begin{equation}
\label{eq:marginal-bound}
    \mathcal{F}^{[n]}_{k_{\rm in}}(\psi) 
    \;\leq\;
    {_{k_{\rm in}}\langle}{\psi} |\,\Big( \Tr^{(k_{\rm in})} \Big[\mathcal{J}^{[n]}_{k_{\rm in}}( |\Psi\rangle\langle \Psi|)\Big]\Big)\,\ket{\psi}_{k_{\rm in}},
\end{equation}
which over-credits events in which the local site happens to look
correct while the background has been damaged. Throughout this work we
adopt the stricter, full many-body benchmark of
Eq.~\eqref{eq:fidelity-effective}, which is computed exactly by the
compression~\eqref{eq:isometric-compression}.

We conclude the section by noticing that from Eq.~\eqref{eq:Jn-q} it follows that 
 $\mathcal{J}^{[n]}_{V_{k_{\rm in}}}$ admits the same decomposition by number of faulty rounds, i.e.
 \begin{equation}
\label{eq:Jn-qv}
    \mathcal{J}^{[n]}_{V_{k_{\rm in}}}
    = \sum_{m=0}^{n} q^m(1-q)^{n-m}\,
    \mathcal{J}^{[n|m]}_{V_{k_{\rm in}}},
\end{equation}
with 
\begin{eqnarray}
\label{eq:isometric-compression-Vk}
    &&\mathcal{J}^{[n|m]}_{V_{k_{\rm in}}}
    := {\mathcal{V}^\dag}_{k_{\rm in}} \circ \mathcal{J}^{[n|m]}_{k_{\rm in}} \circ {\mathcal{V}}_{k_{\rm in}}\\&&  =   \sum_{k_m> \cdots >k_1\geq 0}^{n-1} 
    {\mathcal{V}^\dag}_{k_{\rm in}}
\circ 
    \left(\bm{\Lambda}^{(k_m)}_{k_{\rm in}}\circ
    \cdots\circ\bm{\Lambda}^{(k_1)}_{k_{\rm in}}\right) \circ {\mathcal{V}}_{k_{\rm in}},
\nonumber 
\end{eqnarray}
the isometrically compressed projection of the map $\mathcal{J}^{[n|m]}_{{k_{\rm in}}}$ 
defined in Eq.~\eqref{eq:Jn-m-q}.

Consistently with the above definitions 
one can  also introduce
the  isometric compressions of the super-operators 
$\bm{\Lambda}^{(k)}_{k_{\rm in}}$ 
and $\bm{\Phi}^{(k)}_{k_{\rm in}}$ to the logical space,
i.e.
\begin{align}
\label{eq:Lambda-V}
    \bm{\Lambda}^{(k)}_{V_{k_{\rm in}}}
    &:= {\mathcal V^\dagger}_{k_{\rm in}}    \circ \bm{\Lambda}^{(k)}_{k_{\rm in}} \circ{\mathcal V}_{k_{\rm in}}\\ &= \nonumber    {\mathcal V^\dagger}_{k_{\rm in}}    \circ
    \mathcal{U}^{[-k]}_{k_{\rm in}}    \circ \bm{\Lambda}\circ
    \mathcal{U}^{[k]}_{k_{\rm in}}\circ{\mathcal V}_{k_{\rm in}}\\\nonumber
    &= {\mathcal V^{\dag}_{k_{\rm in}+k}}    \circ \bm{\Lambda} \circ{\mathcal V}_{k_{\rm in}+k} = \bm{\Lambda}_{\kappa},\nonumber\\
    \bm{\Phi}^{(k)}_{V_{k_{\rm in}}}
    &:= {\mathcal V^\dagger}_{k_{\rm in}}    \circ \bm{\Phi}^{(k)}_{k_{\rm in}} \circ{\mathcal V}_{k_{\rm in}}\nonumber\\ &= (1-q) {\mathcal I}_{\rm log}+ q \bm{\Lambda}_{\kappa}
    =\bm{\Phi}_{\kappa},  \label{eq:PhiV-def}
\end{align}
in the last identities of both equations we emphasize that  $\bm{\Lambda}^{(k)}_{V_{k_{\rm in}}}$ 
and $\bm{\Phi}^{(k)}_{V_{k_{\rm in}}}$
only depend upon the 
sum $\kappa:=k_{\rm in}+k$, not on the individual values of $k$ and 
$k_{\rm in}$. {{A dedicated study of the properties of the maps $\bm{\Lambda}^{(k)}_{V_{k_{\rm in}}}$
is presented in Sec.~\ref{sec:compressed-structure} below.
In general, ${\mathcal J}^{[n|m]}_{V_{k_{\rm in}}}$ differs from the corresponding sum of compositions of compressed faulty rounds. Composing
the compressed maps inserts $\mathcal P^{(k_{\rm in})}$ between physical
fault maps in the pulled-back frame. This removes contributions that leave
and later re-enter the block, including their interference with the
surviving component.
We call {\it projected transfer fidelity}
$\mathcal{F}^{{\rm P}[n]}_{k_{\rm in}}(\psi)$
the value of Eq.~\eqref{eq:fidelity-block} obtained 
replacing each $\bm{\Phi}^{(k)}_{k_{\rm in}}$ 
($\bm{\Lambda}^{(k)}_{k_{\rm in}}$)
with their associated compressed counterparts
 $\bm{\Phi}_{\kappa}$ 
(resp. $\bm{\Lambda}_{\kappa}$), i.e.
\begin{eqnarray}
 \mathcal{F}^{{\rm P}[n]}_{k_{\rm in}}(\psi)
  &=& 
   \langle \psi|\mathcal{J}^{{\rm P}[n]}_{V_{k_{\rm in}}}(|\psi\rangle\langle \psi|)|\psi\rangle\,
   \label{eq:fidelity-block-projected},
\end{eqnarray}
with
\begin{eqnarray}
\label{eq:isometric-compression-Vk-P}
 \mathcal{J}^{{\rm P}[n]}_{V_{k_{\rm in}}}
    &:=& 
 \bm{\Phi}^{(n-1)}_{V_{k_{\rm in}}}\circ
    \cdots \circ\bm{\Phi}^{(0)}_{V_{k_{\rm in}}} \\\nonumber 
    &=& \sum_{m=0}^{n} q^m(1-q)^{n-m}\,
    \mathcal{J}^{{\rm P}[n|m]}_{V_{k_{\rm in}}},\\
\mathcal{J}^{{\rm P}[n|m]}_{V_{{k_{\rm in}}}}
    &:=&   \sum_{k_m> \cdots >k_1\geq 0}^{n-1} 
   \bm{\Lambda}^{(k_m)}_{V_{k_{\rm in}}}\circ
    \cdots\circ\bm{\Lambda}^{(k_1)}_{V_{k_{\rm in}}}.
\end{eqnarray} 
For a known input $\ket{\psi}$, one can measure the fidelity in
Eq.~\eqref{eq:fidelity-block-projected} by testing the background
after each shift. At the new site $\kappa$ we measure
$\{P_\kappa,I_{\mathcal H}-P_\kappa\}$, which tests only the background
since $P_\kappa=I_\kappa\otimes\Pi^{(\kappa)}$. A failed check ends
the trial. If all checks pass, we test the state at $k_{\rm fin}$
against $\ket{\psi}$. The fraction of \emph{all} trials that pass
every test estimates the projected fidelity.
In general, there is no definite ordering between the projected
and ordinary transfer fidelities. Section~\ref{sec:explicit-computation}
gives conditions under which they can be compared.  }}

\subsection{Haar average}

At fixed $k_{\rm in}$ and $n$, a single logical input can give an
overly favorable estimate of transfer performance when the noise
preferentially preserves that state. Haar averaging provides a
basis-independent benchmark of how well the protocol reproduces the
full ideal well-formed output.
The Haar-averaged transfer fidelity integrates over the induced Haar
measure on pure logical input states,
\begin{equation}
    \label{eq:Haar-average}
    \bar{\mathcal{F}}^{[n]}_{k_{\rm in}} = {\mathbb{E}}_{\rm H} \left[\mathcal{F}^{[n]}_{k_{\rm in}}(\psi)\right]:=\int d \mu_{\rm H}(\psi) \,\, \mathcal{F}^{[n]}_{k_{\rm in}}(\psi).
\end{equation}
 The Haar average can be evaluated directly from the compressed map.
Using the trace identity $\Tr(AB) = \Tr[S_{12}(A\otimes B)]$, where $S_{12}$ is the SWAP operator on $\mathbb{C}^d\otimes\mathbb{C}^d$, and the identity
\begin{equation}
{\mathbb{E}}_{\rm H} \left[  (\ket{\psi}\bra{\psi})^{\otimes 2}\right]=
\frac{I_{\rm log}\otimes I_{\rm log} + S_{12}}{d(d+1)}, \label{haaraverage}
\end{equation}
we get 
\begin{eqnarray}
    \bar{\mathcal{F}}^{[n]}_{{k_{\rm in}}} &=& {\mathbb{E}}_{\rm H} \left[ \,\Tr\Big[ \ket{\psi}\bra{\psi} \; \mathcal{J}^{[n]}_{V_{{k_{\rm in}}}}(\ket{\psi}\bra{\psi}) \Big]\right]\nonumber \\
    &=&\Tr\!\Big[S_{12}\,(\mathcal I_{\rm log}\otimes\mathcal{J}^{[n]}_{V_{{k_{\rm in}}}})
    \Big({\mathbb{E}}_{\rm H} \left[
    (\ket{\psi}\bra{\psi})^{\otimes 2}\right]
   \Big)\nonumber
    \Big] \\
    &=& \nonumber \frac{\Tr[\mathcal{J}^{[n]}_{V_{{k_{\rm in}}}}(I_{\rm log})]
    +  \Trs[\mathcal{J}^{[n]}_{V_{{k_{\rm in}}}}]}{d(d+1)}\\
    &=&  \frac{ 1-{\rm P}^{[n]}_{k_{\rm in}}(I_{\rm log}/d)}{d+1}
    +  \frac{\Trs[\mathcal{J}^{[n]}_{V_{{k_{\rm in}}}}]}{d(d+1)},\label{eq:haar-avg-final}
\end{eqnarray}
where we used Eq.~\eqref{tracedeficit} for the maximally mixed logical
input $I_{\rm log}/d$. Equation~\eqref{eq:haar-avg-final}
is the average gate fidelity in the presence of leakage~\cite{WoodGambetta2018}
applied to the pulled-back map. For a map $\mathcal C$ on the logical space we
define its super-operator trace by
\begin{equation}\label{eq:Fbar-q}
    \Trs[{\mathcal C}]:=\Tr\!\left[S_{12}(\mathcal I_{\rm log}\otimes{\mathcal C} )(S_{12})\right],
\end{equation}
which is non-negative when $\cal C$ is completely positive. 
In Appendix \ref{subappendixCHOI} we show that the two terms in $\bar{\mathcal{F}}^{[n]}_{{k_{\rm in}}}$ are linked by the inequality
\begin{equation}
 \Trs[\mathcal{J}^{[n]}_{V_{{k_{\rm in}}}}]\leq  d\Tr[\mathcal{J}^{[n]}_{V_{{k_{\rm in}}}}(I_{\rm log})]=
 d^2 \left(1-{\rm P}^{[n]}_{k_{\rm in}}(I_{\rm log}/d)\right).\label{inequalita}
\end{equation}

Accordingly, from  \eqref{eq:haar-avg-final} we can derive the following universal bounds for the average fidelity: 
\begin{eqnarray}1-{\rm P}^{[n]}_{k_{\rm in}}(I_{\rm log}/d)
   \geq \bar{\mathcal{F}}^{[n]}_{{k_{\rm in}}} \geq  \frac{ 1-{\rm P}^{[n]}_{k_{\rm in}}(I_{\rm log}/d)}{d+1}\label{eq:haar-avg-final-bounds}, 
\end{eqnarray}
which depend only on ${\rm P}^{[n]}_{k_{\rm in}}(I_{\rm log}/d)$.

Similarly, for the averaged  projected transfer fidelity we have 
\begin{eqnarray}\nonumber
    \bar{\mathcal{F}}^{{\rm P}[n]}_{{k_{\rm in}}} &=& {\mathbb{E}}_{\rm H} \left[ \,\Tr\Big[ \ket{\psi}\bra{\psi} \; \mathcal{J}^{{\rm P}[n]}_{V_{{k_{\rm in}}}}(\ket{\psi}\bra{\psi}) \Big]\right]\\ 
    &=&  \label{eq:haar-avg-final-P0}
 \frac{\Tr[\mathcal J^{{\rm P}[n]}_{V_{k_{\rm in}}}(I_{\rm log})] +\Trs[\mathcal{J}^{{\rm P}[n]}_{V_{{k_{\rm in}}}}]}{d(d+1)},
 \end{eqnarray}
 with  bounds
 \begin{eqnarray}\label{universalboundforfidelityP}
\frac{\Tr[\mathcal J^{{\rm P}[n]}_{V_{k_{\rm in}}}(I_{\rm log})]}{d} \geq \bar{\mathcal{F}}^{{\rm P}[n]}_{{k_{\rm in}}}
  \geq \frac{\Tr[\mathcal J^{{\rm P}[n]}_{V_{k_{\rm in}}}(I_{\rm log})]}{d(d+1)}.
\end{eqnarray}

\subsection{Special regimes}
\label{sec:explicit-computation}

We now analyze the regimes in which the Haar-averaged transfer fidelity
$\bar{\mathcal{F}}^{[n]}_{k_{\rm in}}$ in Eq.~\eqref{eq:haar-avg-final}
coincides with the averaged projected transfer fidelity
$\bar{\mathcal{F}}^{{\rm P}[n]}_{k_{\rm in}}$ or is bounded below by it.

{\bf No leakage.} 
When the final leakage probability in Eq.~\eqref{tracedeficit} vanishes
for every logical input, we have
\begin{eqnarray}\label{tracedeficitzero}
 {\rm P}^{[n]}_{k_{\rm in}}(\rho) &=& 0, \qquad 
 \forall \rho\in \Dens(\mathcal{H}_{\rm log}),
\end{eqnarray}
leading to a simplified formula for the average transfer fidelity,
\begin{eqnarray}
    \bar{\mathcal{F}}^{[n]}_{{k_{\rm in}}} =  \frac{1}{d+1}
    +  \frac{\Trs[\mathcal{J}^{[n]}_{V_{{k_{\rm in}}}}]}{d(d+1)}. \label{eq:haar-avg-final_no_leack}
\end{eqnarray}
This holds if, for each round offset $k=0,\ldots,n-1$,
the compressed map $\bm{\Lambda}^{(k)}_{V_{k_{\rm in}}}=\bm{\Lambda}_{\kappa}$ is Trace Preserving (TP), i.e.
\begin{equation}\label{tracepres}
 \Tr\big[\bm{\Lambda}_{\kappa}(\rho)\big] = 1,
       \qquad 
 \forall \rho\in \Dens(\mathcal{H}_{\rm log}),
\end{equation}
a condition which is met, e.g. when the physical noise of the model discussed in Sec.~\ref{sec:compressed-structure} is purely dephasing with respect to the computational-basis product backgrounds.
Equation~\eqref{tracepres}  can be equivalently expressed by imposing that the non-compressed map $\bm{\Lambda}^{(k)}_{k_{\rm in}}$ sends the set of WFS density matrices of site $k_{\rm in}$ into itself, i.e.

\begin{eqnarray}\label{noleakagecondition}
       \bm{\Lambda}^{(k)}_{k_{\rm in}}(\varrho_{k_{\rm in}})&=&
      {\mathcal V}_{k_{\rm in}}\circ \bm{\Lambda}^{(k)}_{V_{k_{\rm in}}}(\rho)  ,
\end{eqnarray}
      for all $\varrho_{k_{\rm in}}= {\mathcal V}_{k_{\rm in}} (\rho)$,
      or 
      \begin{eqnarray}\label{noleakagecondition1}
       \bm{\Lambda}^{(k)}_{k_{\rm in}} \circ {\mathcal V}_{k_{\rm in}} = {\mathcal V}_{k_{\rm in}}\circ \bm{\Lambda}^{(k)}_{V_{k_{\rm in}}},
      \end{eqnarray}
      (see Appendix~\ref{sec:no-leakage-proof} for details).
      
To prove that Eq.~\eqref{noleakagecondition1} implies no leakage, observe that, by iteration, this relation can be extended to all recursive applications of the $\bm{\Lambda}^{(k)}_{k_{\rm in}}$'s, i.e. \begin{eqnarray}\label{noleakageconditionconc}
      &&  {\mathcal V^{\dag}}_{k_{\rm in}} \circ \left(\bm{\Lambda}^{(k_m)}_{k_{\rm in}}\circ \cdots     \circ \bm{\Lambda}^{(k_1)}_{k_{\rm in}}\right)\circ {\mathcal V}_{k_{\rm in}}\\\nonumber  && \qquad\qquad  \qquad \qquad=
      \bm{\Lambda}^{(k_m)}_{V_{k_{\rm in}}} \circ \cdots \circ
      \bm{\Lambda}^{(k_1)}_{V_{k_{\rm in}}},
      \end{eqnarray}
where we used Eq.~\eqref{leftinverse}.
Substituting this into Eq.~\eqref{eq:isometric-compression-Vk} leads to
\begin{equation}
\label{eq:Uphi-n|m-q-simplified}
    \mathcal{J}^{[n|m]}_{V_{k_{\rm in}}}
     =  \mathcal{J}^{{\rm P}[n|m]}_{V_{k_{\rm in}}}=
  \sum_{k_m> \cdots >k_1\geq 0}^{n-1} 
    \bm{\Lambda}^{(k_m)}_{V_{k_{\rm in}}}\circ
    \cdots\circ\bm{\Lambda}^{(k_1)}_{V_{k_{\rm in}}}.
\end{equation}
Accordingly, given $\rho\in \Dens({\mathcal H}_{\rm log})$ we have
 \begin{eqnarray}
\nonumber 
    \Tr\big[\mathcal{J}^{[n|m]}_{V_{k_{\rm in}}}(\rho)\big] 
  && =\sum_{k_m> \cdots >k_1\geq 0}^{n-1} 
    \Tr\big[\bm{\Lambda}^{(k_m)}_{V_{k_{\rm in}}}\circ
    \cdots\circ\bm{\Lambda}^{(k_1)}_{V_{k_{\rm in}}}(\rho)\big]\nonumber 
    \\
    && = 
  \sum_{k_m> \cdots >k_1\geq 0}^{n-1} 1 = \binom{n}{m},\label{eq:Uphi-n|m-q-simplified-trace}
\end{eqnarray}
where we used the trace-preserving property~\eqref{tracepres} and the fact that the summation runs over  $\binom{n}{m}$ elements.
 We can hence write 
 \begin{eqnarray}
\nonumber 
    \qquad \Tr\big[\mathcal{J}^{[n]}_{V_{k_{\rm in}}}(\rho)\big] 
  &=&  \sum_{m=0}^{n} q^m(1-q)^{n-m}
  \Tr\big[\mathcal{J}^{[n|m]}_{V_{k_{\rm in}}}(\rho)\big]
    \\\label{eq:Uphi-n|m-simplified-trace}
    &=& \sum_{m=0}^{n} q^m(1-q)^{n-m} \binom{n}{m} = 1,
\end{eqnarray}
which leads to Eq.~\eqref{tracedeficitzero} when substituted into Eq.~\eqref{tracedeficit}.

We finally observe that as a further consequence of
the identity~\eqref{eq:Uphi-n|m-q-simplified} it follows that under the TP condition~\eqref{tracepres} the 
transfer fidelity $\mathcal{F}^{[n]}_{k_{\rm in}}(\psi)$ coincides with the projected one so that
\begin{equation}\label{pequalnp}
 \bar{\mathcal{F}}^{[n]}_{k_{\rm in}} =   \bar{\mathcal{F}}^{{\rm P}[n]}_{k_{\rm in}}.
\end{equation}

{\bf Homogeneous noise.}
In these models, the noise map $\bm{\Lambda}^{(k)}_{V_{k_{\rm in}}}$ does not depend upon the index $k$, i.e. 
\begin{equation}\label{homo}
      \!\!\bm{\Lambda}^{(k)}_{V_{k_{\rm in}}}
      =\bm{\Lambda}^{(0)}_{V_{k_{\rm in}}} =\bm{\Lambda}_{k_{\rm in}}:=
     {\mathcal V^\dagger}_{k_{\rm in}} \circ  \bm{\Lambda} \circ
     {\mathcal V}_{k_{\rm in}}, \quad 0\leq k<n.
\end{equation}
This assumption  holds microscopically for depolarizing, bit-flip, and dephasing faults with the computational-basis product backgrounds of Sec.~\ref{sec:compressed-structure}, but generally fails for amplitude damping, whose compressed map depends on the number of excited background sites and hence on the interface position (see Sec.~\ref{sec:compressed-structure}).

As we shall see in Sec.~\ref{sec:compressed-structure}
per-round preservation of the
well-formed block~\eqref{noleakagecondition1} implies
homogeneity~\eqref{homo}. When this happens 
Eq.~\eqref{eq:Uphi-n|m-q-simplified} becomes
\begin{equation}
    \mathcal{J}^{[n|m]}_{V_{k_{\rm in}}}
     =
  \sum_{k_m> \cdots >k_1\geq 0}^{n-1} 
    \left(\bm{\Lambda}_{k_{\rm in}}\right)^m
     =\binom{n}{m}
    \left(\bm{\Lambda}_{k_{\rm in}}\right)^m,
     \label{eq:Uphi-n|m-q-simplified2}
\end{equation}
so that 
\begin{eqnarray}
\label{eq:Jn-q_new}
    \mathcal{J}^{[n]}_{V_{k_{\rm in}}}
    &=& \sum_{m=0}^{n} q^m(1-q)^{n-m} \binom{n}{m}
   \left(\bm{\Lambda}_{k_{\rm in}}\right)^m\\\nonumber
    &=& \big((1-q){\mathcal I}_{\rm log}+q \bm{\Lambda}_{k_{\rm in}}\big)^n.
\end{eqnarray}
Therefore in this case the average fidelity formula~\eqref{eq:haar-avg-final_no_leack}
further simplifies into 
\begin{align}
\label{eq:haar-avg-final_no_leac_homo}
    \bar{\mathcal F}^{[n]}_{k_{\rm in}}
    &=\frac{1}{d+1}
    +\frac{\Trs\!\big[\big((1-q)\mathcal I_{\rm log}
        +q\bm{\Lambda}_{k_{\rm in}}\big)^n\big]}{d(d+1)}\\
    &=\frac{1}{d+1}
      +\frac{1}{d(d+1)}\sum_{m=0}^n\binom{n}{m}\nonumber\\
    &\qquad\times(1-q)^{n-m}q^m
        \Trs\!\big(\bm{\Lambda}_{k_{\rm in}}^m\big).\nonumber
\end{align}

\textbf{Multi-round no-return.}
{In the pulled-back frame, let 
$Q_{k_{\rm in}}:=I-P_{k_{\rm in}}$ project onto the orthogonal complement of the WFS block.
The {\it multi-round no-return} regime is attained when,
for $k=1,\ldots,n-1$, the map $\bm{\Lambda}^{(k)}_{k_{\rm in}}$
has zero probability
of returning an input supported on the subspace
identified by $Q_{k_{\rm in}}$ to the well-formed block, i.e. 
\begin{eqnarray}\label{eq:multiroundnoreturn}
  \big(\mathcal P^{(k_{\rm in})}\circ \bm{\Lambda}^{(k)}_{k_{\rm in}}\big)(Q_{k_{\rm in}})&=&  P_{k_{\rm in}}\bm{\Lambda}^{(k)}_{k_{\rm in}}(Q_{k_{\rm in}})P_{k_{\rm in}} = 0, \\\nonumber
 && \qquad \qquad\forall k\in\{1, \cdots, n-1\}, 
\end{eqnarray}
which can be cast in the form
\begin{equation}
\label{eq:no-return-condition}
    \mathcal P^{(k_{\rm in})}\circ\bm{\Lambda}^{(k)}_{k_{\rm in}}
    =
    \mathcal P^{(k_{\rm in})}\circ\bm{\Lambda}^{(k)}_{k_{\rm in}}
      \circ\mathcal P^{(k_{\rm in})}, \quad \forall k\in\{1, \cdots, n-1\}.
\end{equation}
Equation~\eqref{eq:no-return-condition} shows that the well-formed output depends only
on the well-formed input block, even in the presence of coherences.
To see the equivalence of Eqs.~\eqref{eq:multiroundnoreturn}
and~\eqref{eq:no-return-condition}, expand the former in a Kraus
representation $\{K^{(k)}_{k_{\rm in}}(\mu)\}_{\mu}$ of
$\bm{\Lambda}^{(k)}_{k_{\rm in}}$. Each term is positive semidefinite,
so the sum vanishes precisely when
\begin{eqnarray}\label{eq:multiroundnoreturn1}
&&P_{k_{\rm in}} \;K^{(k)}_{k_{\rm in}}(\mu) \;Q_{k_{\rm in}}=0 \quad  \forall
 \mu, \\\nonumber 
 && \qquad \qquad  \qquad\qquad\forall k\in\{1, \cdots, n-1\}.
\end{eqnarray}
Applying
Eq.~\eqref{eq:no-return-condition} at each insertion in
Eq.~\eqref{eq:isometric-compression-Vk} and using
$\mathcal P^{(k_{\rm in})}=\mathcal V_{k_{\rm in}}\circ
\mathcal V^\dagger_{k_{\rm in}}$ gives the sector composition in
Eq.~\eqref{eq:Uphi-n|m-q-simplified}.
Hence the projected and unprojected protocols have the same final
compressed map and satisfy Eq.~\eqref{pequalnp}. The trace deficit
in Eq.~\eqref{eq:haar-avg-final} can still be nonzero.

\textbf{Background-incoherent noise.}
For a discussion of coherent and incoherent leakage see
Ref.~\cite{Wallman2016Leakage}.
We call the physical noise $\bm{\Phi}$ background-incoherent when,
for every round offset $k=0,\ldots,n-1$, the super-operator $\bm{\Lambda}^{(k)}_{k_{\rm in}}$ admits
a Kraus representation $\{K^{(k)}_{k_{\rm in}}(\mu)\}_{\mu}$ in which each individual element satisfies either
the constraint 
\begin{equation}
\label{eq:non-splitting}
    Q_{k_{\rm in}} K^{(k)}_{k_{\rm in}}(\mu) P_{k_{\rm in}}=0,
\end{equation}
or 
\begin{equation}
\label{eq:non-splitting2}
    P_{k_{\rm in}} K^{(k)}_{k_{\rm in}}(\mu) P_{k_{\rm in}}=0.
\end{equation}
We emphasize that, for a fixed $k$, the background-incoherent condition allows some Kraus operators to satisfy~\eqref{eq:non-splitting} and the others to satisfy~\eqref{eq:non-splitting2}. If all Kraus operators satisfy the first condition at every visited
site, the compressed faulty-round maps are trace preserving
[Eq.~\eqref{tracepres}]. If all satisfy the second at a given site,
then $\bm{\Lambda}_\kappa=0$ there (Sec.~\ref{sec:compressed-structure}).
Notice also that for the product noise of Eq.~\eqref{general-noise} and a product
background, the background-incoherent condition  holds whenever each local
fault Kraus operator sends a background factor either to a multiple
of itself or to an orthogonal vector. Computational-basis backgrounds
satisfy this condition for Pauli faults, amplitude damping, and
generalized amplitude damping~\cite{vetrano2026generalized}.

\begin{proposition}[Bounds on the unprojected fidelity]
\label{prop:no-return-bound}
For background-incoherent noise, the following bounds hold for every
input $\ket{\psi}$,
\begin{equation}
\label{eq:no-return-bound}
    \mathcal F^{{\rm P}[n]}_{k_{\rm in}}(\psi)
    \leq \mathcal F^{[n]}_{k_{\rm in}}(\psi)
    \leq \mathcal F^{{\rm P}[n]}_{k_{\rm in}}(\psi)
       + (1-r^{(n-1)}_{k_{\rm in}}),
\end{equation}
with $r^{(0)}_{k_{\rm in}}:=1$ and
\begin{equation}\label{deferrepiccolo}
   r^{(n)}_{k_{\rm in}}:= 
   \prod_{k=0}^{n-1} R_{k_{\rm in}+k},
\end{equation}
where 
for $\kappa=k_{\rm in}+k$,
\begin{equation}
    \label{defRk}  R_\kappa:=\bra{B^{(\kappa)}}\Bigl(\bigotimes_{i\ne\kappa}\Phi_i\Bigr)
        (\Pi^{(\kappa)})\ket{B^{(\kappa)}},
\end{equation}
is the survival probability of the background state $\ket{B^{(\kappa)}}$
under the action of noise.
The same bound applies to in-place compilation with projection at
the fixed interface after each pulse (Sec.~\ref{sec:gate-compilation}), with $r^{(n-1)}_{k_{\rm in}}$ replaced by $R_k^{r-1}$ for $r\geq1$
pulses.
\end{proposition}
Only the first $n-1$ rounds enter the upper bound, since
population that leaves the well-formed block for the first time in
the last round cannot return. In particular, the two fidelities
coincide for $n=1$.
The proof is presented in Appendix~\ref{sec:no-return-proof}.
Since $R_\kappa$ is independent of the input, Haar averaging gives
\begin{equation}
\label{eq:no-return-bound-average}
    \bar{\mathcal F}^{{\rm P}[n]}_{k_{\rm in}}
    \leq \bar{\mathcal F}^{[n]}_{k_{\rm in}}
    \leq \bar{\mathcal F}^{{\rm P}[n]}_{k_{\rm in}}
       + (1-r^{(n-1)}_{k_{\rm in}}).
\end{equation}
A tighter estimate in terms of the final population of
the well-formed block is given in Eq.~\eqref{eq:returned-weight}.
Observe  that 
the fault-free background branch in Eq.~\eqref{defRk} gives the following (achievable) lower
bounds
\begin{equation}\label{RNBR}
    R_{\kappa}\geq R_{\rm NBR}:=(1-p)^{L-1}, 
\end{equation}
and
\begin{equation}\label{boundonr}
    r^{(n)}_{k_{\rm in}} \geq r_{\rm NBR}:=(1-p)^{n(L-1)},
\end{equation}
which give a weaker bound in terms of $p$ and $L$ alone,
\begin{equation}
\label{eq:no-return-bound-average-univ}
    \bar{\mathcal F}^{{\rm P}[n]}_{k_{\rm in}}
    \leq \bar{\mathcal F}^{[n]}_{k_{\rm in}}
    \leq \bar{\mathcal F}^{{\rm P}[n]}_{k_{\rm in}}
       + (1-(1-p)^{(n-1)(L-1)}).
\end{equation}

 Notice finally that for models which verify the TP condition~\eqref{tracepres}, 
$\mathcal F^{[n]}_{k_{\rm in}}(\psi) =
\mathcal F^{{\rm P}[n]}_{k_{\rm in}}(\psi)$, and 
both inequalities in Eq.~\eqref{eq:no-return-bound} become equalities.
If $\bm{\Lambda}_\kappa=0$ at a visited site, the projected fidelity
vanishes for the product model considered here. Leaked population
can still contribute to the ordinary fidelity if it returns later.
}

\subsection{Structure of the compressed noise maps}
\label{sec:compressed-structure}

In this section we study the compressed 
maps $\bm{\Phi}_{\kappa}$ and 
$\bm{\Lambda}_{\kappa}$, and their connection with the physical maps
$\Delta_i$. As in Eq.~\eqref{eq:Lambda-V}, $\kappa=k_{\rm in}+k$ is
the interface site and $k$ counts the shifts before the round.

Using the product form of $\bm{\Phi}$, we obtain
\begin{align}\nonumber
    \bm{\Phi}_{\kappa}(\rho)
    &=\mathcal V_\kappa^\dagger
        \bigl[\bm{\Phi}(\rho_\kappa\otimes\Pi^{(\kappa)})\bigr]\\
    &=\mathcal V_\kappa^\dagger\!\left[
        \Phi_\kappa(\rho_\kappa)\otimes
        \Bigl(\bigotimes_{i\ne\kappa}\Phi_i\Bigr)(\Pi^{(\kappa)})
        \right]\nonumber\\
    &=R_\kappa\,\Phi_V(\rho),\label{eq:Phik-exact}
\end{align}
with $R_\kappa$ defined in Eq.~\eqref{defRk},
and
\begin{equation}
    \label{eq:PhiV-exact}
    \Phi_V:=(1-p)\mathcal I_{\rm log}+p\Delta_V,
\end{equation}
 the logical copy of the single-site channel $\Phi_\kappa$, with
$\Delta_V$ the logical copy of $\Delta_\kappa$. Notice that all dependence on the
interface position is carried by $R_\kappa$, and that  trace preservation holds at site $\kappa$ precisely when $R_{\kappa}=1$.
Writing $\kappa_j=k_{\rm in}+j$, Eqs.~\eqref{eq:isometric-compression-Vk-P}
and~\eqref{deferrepiccolo} give
\begin{equation}
\label{eq:projected-product-1}
\begin{aligned}
    \mathcal J^{{\rm P}[n]}_{V_{k_{\rm in}}}
=\bm{\Phi}_{\kappa_{n-1}}\circ\cdots\circ\bm{\Phi}_{\kappa_0}=r^{(n)}_{k_{\rm in}} \;\Phi_V^{\,n}.
\end{aligned}
\end{equation}
The two trace terms in
Eq.~\eqref{eq:haar-avg-final-P0} are
\begin{align}
    \Tr[\mathcal J^{{\rm P}[n]}_{V_{k_{\rm in}}}(I_{\rm log})]
    &= r^{(n)}_{k_{\rm in}}\; d,\\
    \Trs[\mathcal J^{{\rm P}[n]}_{V_{k_{\rm in}}}]
    &=r^{(n)}_{k_{\rm in}} \;
    \Trs[\Phi_V^{\,n}],
\end{align}
giving the projected fidelity
\begin{eqnarray}
    \bar{\mathcal{F}}^{{\rm P}[n]}_{{k_{\rm in}}} 
    &=& r^{(n)}_{k_{\rm in}}  \; 
 \frac{d +\Trs[\Phi_V^{\,n}]}{d(d+1)}\label{eq:haar-avg-final-P-exact},
 \end{eqnarray}
which we can bound from below using Eq.~\eqref{boundonr} by replacing
$r^{(n)}_{k_{\rm in}}$ with $r_{\rm NBR}$.
From \eqref{universalboundforfidelityP} we can also write
\begin{eqnarray}
  r^{(n)}_{k_{\rm in}}  \geq \bar{\mathcal{F}}^{{\rm P}[n]}_{{k_{\rm in}}} 
    \geq \frac{r^{(n)}_{k_{\rm in}}}{d+1}   \label{eq:haar-avg-final-P-exact-bounds}.
 \end{eqnarray}

We observe that in the special case of qubits ($d=2$), the above expression admits a further simplification 
\begin{equation}
\label{eq:Fbar-untwirled}
   \bar{\mathcal F}^{{\rm P}[n]}_{k_{\rm in}}
    =\frac{r^{(n)}_{k_{\rm in}}}{2}
      \left[1+\frac{\Tr(T^n)}{3}\right],
\end{equation}
with  $T$ being the Bloch 
matrix which represents the channel $\Phi_V$ (see
Appendix~\ref{subappendixCHOI}).

Consider next  the faulty component $\bm{\Lambda}_{\kappa}$ of 
$\bm{\Phi}_{\kappa}$.
Substituting Eqs.~\eqref{eq:Phik-exact} and~\eqref{eq:PhiV-exact}
into Eq.~\eqref{eq:PhiV-def} gives
\begin{equation}\label{deflambdaorder-fullorders}
    \bm{\Lambda}_{\kappa}
    =a_{\kappa}\,\mathcal I_{\rm log}+b_{\kappa}\,\Delta_V,
\end{equation}
with $a_{\kappa}$ and $b_{\kappa}$ two nonnegative weights defined as
\begin{align}
a_{\kappa}
    := 
      \frac{1-p}{q}\bigl(R_{\kappa}-R_{\rm NBR}\bigr),
    \label{defAB-full} \qquad
b_{\kappa}
    := 
      \frac{pR_{\kappa}}{q},
\end{align}
with $R_{\rm NBR}$ the lower bound on $R_{\kappa}$ defined in~\eqref{RNBR}.
For $0<p<1$, $a_\kappa=0$ precisely when $R_\kappa=R_{\rm NBR}$.
Equality holds precisely when every nonempty subset of background
faults gives zero overlap with $\ket{B^{(\kappa)}}$. We call this
the \textit{No Background Return} (NBR) condition. This is a single-round property.
A later fault can still restore the background. At $p=1$, $a_\kappa$
vanishes for any background.
If NBR holds at every visited interface, $r^{(n)}_{k_{\rm in}}$ coincides with its minimal value $r_{\rm NBR}$ and Eq.~\eqref{eq:haar-avg-final-P-exact} gives
\begin{eqnarray}
    \bar{\mathcal{F}}^{{\rm P}[n]}_{{k_{\rm in}}} \big|_{\rm NBR}
    &=&  
 r_{\rm NBR} \frac{d +\Trs[\Phi_V^{\,n}]}{d(d+1)}.\label{eq:haar-avg-final-P-lower}
 \end{eqnarray}
Equation~\eqref{deflambdaorder-fullorders} instead gives
\begin{equation}
    \bm{\Lambda}_{\kappa}\big|_{\rm NBR}
    = \tfrac{p(1-p)^{L-1}}{1-(1-p)^{L}} \,\Delta_V ,
    \label{deflambdaorder-fullorders-no-return}
\end{equation}
 implying that 
under NBR the compressed faulty-round map $\bm{\Lambda}_{\kappa}$
is homogeneous. For $L=1$ the weight is one while for $L>1$ this weight decreases with $p$, from $1/L$ as $p\to0^+$ to
zero at $p=1$.

In general the trace of the compressed output on a normalized input is
\begin{equation}
    t_{\kappa}:=a_{\kappa}+b_{\kappa}
    =1-\frac{1-R_{\kappa}}{q}.
    \label{eq:t-exact}
\end{equation}
For $t_{\kappa}>0$, setting $\nu_{\kappa}:=a_{\kappa}/t_{\kappa}$ gives
\begin{equation}
    \bm{\Lambda}_{\kappa}
    =t_{\kappa}\bigl[\nu_{\kappa}\mathcal I_{\rm log}
        +(1-\nu_{\kappa})\Delta_V\bigr].
    \label{deflambdaorder-fullorders-mixture}
\end{equation}
For $0<p<1$ the weight $b_\kappa$ is strictly positive since
$R_\kappa\geq(1-p)^{L-1}$. Thus $t_\kappa=0$ is possible only at
$p=1$, where $q=1$ and $t_\kappa=R_\kappa$. In this case zero survival
makes both $\bm{\Lambda}_\kappa$ and $\bm{\Phi}_\kappa$ vanish.
At $p=0$ the evolution is noiseless and the conditional map is undefined.

Under trace preservation at site  $\kappa$ ($R_{\kappa}=1$), the compressed faulty map reduces to 
\begin{equation}
    \bm{\Lambda}_{\kappa}\big|_{\rm TP}
    =\frac{q-p}{q}\,\mathcal I_{\rm log}+\frac{p}{q}\,\Delta_V.
    \label{deflambdaorder-fullorders-mixtureNL}
\end{equation}
Since $p$ and the logical copy $\Delta_V$ are common to the sites in
our iid model, trace preservation at every visited interface implies
spatial homogeneity.

\textbf{Examples.}
The parameters $R_{\kappa}$ which define the compressed map
depend on the physical noise and on the background state. In this final part of the section we present some
examples based on the qubit lattice model of Appendix~\ref{sec:example-global}, where each
background site is in a computational-basis state. The conditional maps below use $p>0$.

We first look into the case of
\textit{pure dephasing.} We consider  $\Delta_V(\rho)=\sigma^z\rho\sigma^z$.
In this case the background domains are preserved, so $R_{\kappa}=1$ for all $\kappa$ and the compressed map is TP.
Observing that  $\Phi_V$ has eigenvalues
$1,1,1-2p,1-2p$ with eigenvectors in the computational basis $\ket{0}\bra{0}$, $\ket{1}\bra{1}$, $\ket{0}\bra{1}$, $\ket{1}\bra{0}$, Eq.~\eqref{eq:haar-avg-final-P-exact}
can be explicitly evaluated giving 
\begin{equation}
    \bar{\mathcal F}^{[n]}_{k_{\rm in}}=\bar{\mathcal F}^{{\rm P}{[n]}}_{k_{\rm in}} = \frac{2+(1-2p)^n}{3}.
\end{equation}

Let us now consider the case of \textit{a bit flip.} In this case, we take $\Delta_V(\rho)=\sigma^x\rho\sigma^x$.
In the physical frame, the Kraus operators of $\bm{\Lambda}$ are
weighted products of $\sigma^x$ on the faulty sites and identities
elsewhere. Pulling them back as in Eq.~\eqref{defLAMBDAk} shows that the noise model is background-incoherent
(indeed it fulfills~\eqref{eq:non-splitting2} whenever the Kraus operator acts 
with $\sigma^x$ on at least one element of the background, and ~\eqref{eq:non-splitting}
otherwise).  
Furthermore, since any fault on the background produces a state orthogonal to the
original background, the model fulfills also the NBR condition $R_{\kappa}=(1-p)^{L-1}$. 
Exploiting the fact that eigenvalues of $\Phi_V$
are again $1,1,1-2p,1-2p$, with the fixed Pauli direction now
$\sigma^x$, the projected Haar-averaged fidelity at fixed $k_{\rm in}$ can then be evaluated via Eq.~\eqref{eq:haar-avg-final-P-lower}, leading to 
\begin{equation}
    \bar{\mathcal F}^{{\rm P}[n]}_{k_{\rm in}}
    =(1-p)^{n(L-1)}\,\frac{2+(1-2p)^n}{3}.
\end{equation}
The unprojected fidelity $\bar{\mathcal F}^{[n]}_{k_{\rm in}}$ can finally be bounded using~\eqref{eq:no-return-bound-average}.

Another example is the one of an \textit{amplitude damping channel.} In this case, 
we consider  $\Delta_V=\Delta_\gamma^{\rm AD}$ with Kraus operators
$K(0)=\ket{0}\!\bra{0}+\sqrt{1-\gamma}\ket{1}\!\bra{1}$ and
$K(1)=\sqrt{\gamma}\ket{0}\!\bra{1}$ in the ground and excited basis
of Appendix~\ref{sec:example-global}, where $0\leq\gamma\leq1$.
Since $\ket{B^{(\kappa)}}$ is a product of ground and excited states,
this noise is also background-incoherent. Proposition~\ref{prop:no-return-bound}
therefore bounds the average transfer fidelity in terms of the projected
one. The survival under a fault is $1$ on a ground-state background site
and $1-\gamma$ on an excited background site. Writing $n_e(\kappa)$ for the number of excited sites in $|B^{(\kappa)}\rangle$, this gives
\begin{align}
R_{\kappa}&=(1-p\gamma)^{n_e(\kappa)},\\
r^{(n)}_{k_{\rm in}}&= \label{defradc}
   (1-p\gamma)^{\sum_{k=0}^{n-1} n_e(k_{\rm in}+k)}.
\end{align}

To compute the projected average fidelity we use 
\eqref{eq:Fbar-untwirled}, observing that in this case 
the Bloch matrix $T$ is diagonal with eigenvalues
$\lambda_\perp=1-p+p\sqrt{1-\gamma}$ in the two transverse directions
and $\lambda_z=1-p\gamma$ along $z$. This gives
\begin{equation}
    \bar{\mathcal F}^{{\rm P}[n]}_{k_{\rm in}}
    = \frac{r^{(n)}_{k_{\rm in}}}{6}
      \bigl(3+2\lambda_\perp^n+\lambda_z^n\bigr),
\end{equation}
with  $r^{(n)}_{k_{\rm in}}$ as in  \eqref{defradc}.

Finally, we consider the case of \textit{depolarizing noise.} 
Assume the single-site fault map has logical
representative $\Delta_V=\mathcal D_{\eta}$, where
\begin{equation}
\label{eq:Delta-dep}
    \mathcal D_{\eta}(\rho)
    := (1-\eta)\rho+\eta\,\Tr(\rho)\frac{I_{\rm log}}{2},
\end{equation}
with  $\eta\in[0,4/3]$. 
For the computational-basis background considered here the noise is
background-incoherent, although leakage and return are possible.
It is however homogeneous.  Indeed for each ${\kappa}$
the background site survives a
fault with constant probability $1-\eta/2$, giving
\begin{eqnarray}
\label{defRkdp}
    R_{\kappa}&=&(1-p\eta/2)^{L-1}, \\
    r^{(n)}_{k_{\rm in}} &=& (1-p\eta/2)^{n(L-1)}.
\end{eqnarray}
The associated compressed round map can hence be expressed as  
\begin{equation}
\label{eq:PhiV-dep}
    \bm{\Phi}_{\kappa}=(1-p\eta/2)^{L-1} \,\mathcal D_{p\eta}, 
\end{equation}
since $\Phi_V=(1-p)\mathcal I_{\rm log}+p\mathcal D_\eta=\mathcal D_{p\eta}$.
Its Bloch matrix is $(1-p\eta)I_3$, so Eq.~\eqref{eq:Fbar-untwirled} gives
\begin{equation}
\label{eq:Fbar-dep}
    \bar{\mathcal F}^{{\rm P}[n]}_{k_{\rm in}}
    = \frac{(1-p\eta/2)^{n(L-1)}}{2}\bigl[1+(1-p\eta)^n\bigr].
\end{equation}

\subsection{Exact physical noise mapping via logical twirling}
\label{sec:twirling_justification}

How much can we learn about transfer over $n$ shifts from measurements
on a single shift at a time? For bounds on the fidelity
of a composition of channels in terms of the individual fidelities,
see Ref.~\cite{CarignanDugas2019}. In Eq.~\eqref{eq:Fbar-untwirled} the logical
part of the projected fidelity depends on $\Tr(T^n)$, whereas the single-shift
average involves only $\Tr T$. By choosing the logical frame independently
in each round and undoing the frame change before the shift, we replace
$\Tr(T^n)/3$ by $(\Tr T/3)^n$ in the frame average for a common local
channel $\Phi_V$. This gives the
projected fidelity of the randomized protocol. Under the conditions
of Eq.~\eqref{eq:chain-of-bounds}, the same single-shift data also
give a lower bound on the Haar-averaged fidelity of ordinary transfer,
with no intermediate measurements or frame changes.

In each round, we independently sample a single-qubit Clifford
$C\in\mathcal C_1$ uniformly.
An ideal frame unitary $\widehat C_\kappa$ satisfies
$\widehat C_\kappa V_\kappa=V_\kappa C$ and acts before the noise.
Its inverse acts after the noise and before the shift, preserving the
ideal transfer~\cite{Emerson2005,Dankert2009,wallman2016noise}.
We use the full single-qubit Clifford group here. A Pauli
twirl alone can leave different contractions along the three Pauli axes.
The single-round compression depends only on the
restriction of the frame unitaries to the well-formed block.
For the faulty-round map
$\bm{\Lambda}_\kappa$ of Eq.~\eqref{deflambdaorder-fullorders},
the frame average is
\begin{equation}
\label{eq:twirl-def}
    \bm{\Lambda}_{\kappa,\rm twirl}(X)
    = \frac{1}{|\mathcal C_1|}\sum_{C\in\mathcal C_1}
        C^\dagger\bm{\Lambda}_\kappa(CXC^\dagger)C .
\end{equation}
The single-qubit Clifford group is a unitary $2$-design, so its twirl
acts as a scalar on each of the identity and traceless operator
subspaces~\cite{Dankert2009,Caravelli2021}. Hence
\begin{equation}
\label{eq:twirled-depol-general}
    \bm{\Lambda}_{\kappa,\rm twirl}
    =t_\kappa\,\mathcal D_{\epsilon_\kappa},
\end{equation}
where we use the depolarizing map of Eq.~\eqref{eq:Delta-dep},
\begin{equation}
\label{eq:eff-dep}
    \mathcal D_\epsilon(X)
    := (1-\epsilon)X+\epsilon\,\Tr(X)\frac{I_{\rm log}}{2}.
\end{equation}
Here $t_\kappa=a_\kappa+b_\kappa$ is the probability of surviving
a faulty round. For $t_\kappa>0$, $\epsilon_\kappa\in[0,4/3]$
is the depolarizing parameter of the normalized surviving block.
Values $\epsilon_\kappa>1$ give a negative Bloch contraction
$1-\epsilon_\kappa$. If $t_\kappa=0$, the compressed map vanishes
and $\epsilon_\kappa$ can be set to zero.

The quantities $\Tr[\bm{\Lambda}_\kappa(I_{\rm log})]$ and
$\Trs(\bm{\Lambda}_\kappa)$ are invariant under a change of frame.
The depolarizing map has eigenvalue $1$ on $I_{\rm log}$ and
eigenvalue $1-\epsilon_\kappa$ on each of the three traceless
directions. Equating the traces of the map before and after twirling gives
\begin{align}
\label{eq:t-eps-exact}
    t_\kappa &= \tfrac12\Tr[\bm{\Lambda}_\kappa(I_{\rm log})],\nonumber\\
    \epsilon_\kappa
    &=\frac{4t_\kappa-\Trs(\bm{\Lambda}_\kappa)}{3t_\kappa}
    \qquad(t_\kappa>0).
\end{align}
Since $\Trs(\mathcal I_{\rm log})=4$, the decomposition
$a_\kappa\mathcal I_{\rm log}+b_\kappa\Delta_V$ gives
\begin{equation}
\label{eq:qeps-bound}
\begin{split}
    \epsilon_{\rm loc} &:=\frac{4-\Trs(\Delta_V)}{3},
    \qquad t_\kappa\epsilon_\kappa=b_\kappa\epsilon_{\rm loc},\\
    q\epsilon_\kappa &=p\,\epsilon_{\rm loc}\leq\frac{4p}{3}
    \qquad (t_\kappa=1).
\end{split}
\end{equation}
The last line uses $R_\kappa=1$ and $b_\kappa=p/q$
in the trace-preserving case. The bound follows from
$\Trs(\Delta_V)=\sum_\mu|\Tr(K_\mu)|^2\geq0$ for the Kraus
operators $K_\mu$ of $\Delta_V$. For $t_\kappa=1$ we recover
\begin{equation}
\label{eq:twirled-depol}
    \bm{\Lambda}_{\kappa,\rm twirl}=\mathcal D_{\epsilon_\kappa},
\end{equation}
with the usual relation between the depolarizing parameter and
the super-operator trace of a trace-preserving channel
\cite{Horodecki1999,Nielsen2002,Emerson2005,Dankert2009},
\begin{equation}
\label{eq:epsilon-exact}
    \epsilon_\kappa=\frac{4-\Trs(\bm{\Lambda}_\kappa)}{3}.
\end{equation}

\paragraph*{Frame- and Haar-averaged fidelity.}
The ideal shifts act as the identity in the logical frame, since
Eqs.~\eqref{eq:ideal-transfer} and~\eqref{def:calun_k} give
\begin{equation}
\label{eq:compressed-shift}
    \mathcal V^\dagger_{k+s}\circ\mathcal U^{[s]}_k
    \circ\mathcal V_k=\mathcal I_{\rm log}.
\end{equation}
Let $k_s=k_{\rm in}+s-1$ denote the interface site in round $s$, and
let $\bm C=(C_1,\ldots,C_n)$ be the frame realization.
Write $\mathcal J^{[n;\,\bm C]}_{V_{k_{\rm in}}}$ for the full
compressed map for these frames and
$\mathcal J^{[n|m;\,\bm C]}_{V_{k_{\rm in}}}$ for its $m$-fault sector.
With common $q$, the full map is the sum of these sectors with weights
$q^m(1-q)^{n-m}$, as in Eq.~\eqref{eq:Jn-qv}.
We use the superscript $\mathrm P$ to denote the maps with projection
after each round, such as $\mathcal J^{{\rm P}[n;\,\bm C]}_{V_{k_{\rm in}}}$.
In the projected maps the round compressions compose in round order.
This composition also gives the final well-formed block of the
unprojected protocol when leakage vanishes in each round or when the
multi-round no-return condition of Eq.~\eqref{eq:no-return-condition}
holds.

Write $\bm{\Lambda}_{k_s,C_s}(X)=
C_s^\dagger\bm{\Lambda}_{k_s}(C_sXC_s^\dagger)C_s$.
Independence of the frames means that the average of an ordered
fault history factorizes,
\begin{align}
\label{eq:twirl-composition}
    &\E_{\bm C}\bigl[\bm{\Lambda}_{k_{s_m},C_{s_m}}\circ\cdots
                      \circ\bm{\Lambda}_{k_{s_1},C_{s_1}}\bigr]
    \nonumber\\
    &\qquad=\bm{\Lambda}_{k_{s_m},\rm twirl}\circ\cdots
                 \circ\bm{\Lambda}_{k_{s_1},\rm twirl},
    \qquad s_1<\cdots<s_m .
\end{align}
This step uses ideal frame operations that preserve the encoding
and frame-independent noise. A single common frame conjugates
the whole projected transfer map and preserves its super-operator trace.
Independent frames give the product of the single-round averages
in Eq.~\eqref{eq:twirl-composition}.

For independent rounds with round-dependent noise, let $q_s$ be
the probability of at least one fault in round $s$. Write $t_s$ and
$\epsilon_s$ for the corresponding parameters at interface $k_s$. The full averaged compressed round is
\begin{equation}
    (1-q_s)\mathcal I_{\rm log}+q_s t_s\mathcal D_{\epsilon_s}.
\end{equation}
Its eigenvalues are $1-q_s(1-t_s)$ on $I_{\rm log}$ and
$1-q_s[1-t_s(1-\epsilon_s)]$ on the traceless subspace.
Denote their products over all rounds by $u$ and $v$, respectively.
By independence the frame-averaged projected map
$\mathcal C_n=\E_{\bm C}[\mathcal J^{{\rm P}[n;\,\bm C]}_{V_{k_{\rm in}}}]$
acts by $u$ on the identity and by $v$ on the traceless subspace.
We denote by $\bar{\mathcal F}^{{\rm P}[n]}_{k_{\rm in}}$ the Haar average of the projected fidelity in
Eq.~\eqref{eq:fidelity-block-projected}. We write $\bar{\mathcal F}^{{\rm P}[n]}_{k_{\rm in},{\rm twirl}}$ for the
projected fidelity averaged over both Haar inputs and independent
Clifford frames.

The traces entering the qubit Haar average
in Eq.~\eqref{eq:haar-avg-final-P0} are
$\Tr[\mathcal C_n(I_{\rm log})]=2u$ and $\Trs(\mathcal C_n)=u+3v$, giving
\begin{align}
\label{eq:Fbar-inhomogeneous}
    \bar{\mathcal F}^{{\rm P}[n]}_{k_{\rm in},{\rm twirl}}
    &= \frac12\Biggl\{\prod_{s=1}^n [1-q_s(1-t_s)] \nonumber\\
    &\quad+\prod_{s=1}^n [1-q_s(1-t_s(1-\epsilon_s))]\Biggr\}.
\end{align}
The first product, $u$, is the probability of passing all background
checks. The joint probability of passing these checks and the final
qubit test is $(u+v)/2$. If we count only the trials that pass the background checks,
the conditional fidelity is $(u+v)/(2u)$ for $u>0$.

For example, with amplitude damping the number of excited background
sites $n_e(k_s)$ can change along the trajectory
(Appendix~\ref{sec:example-global}). The Kraus operators in the amplitude
damping example give $\Trs(\Delta_\gamma^{\rm AD})=(1+\sqrt{1-\gamma})^2$.
Equation~\eqref{eq:qeps-bound} then gives, for $t_{k_s}>0$,
\begin{equation}
\label{eq:eps-AD}
    \epsilon_{k_s}
    =\frac{b_{k_s}}{t_{k_s}}\,
      \frac{4-(1+\sqrt{1-\gamma})^2}{3}.
\end{equation}

\begin{figure}[!t]
    \centering
    \includegraphics[width=1.0\columnwidth]{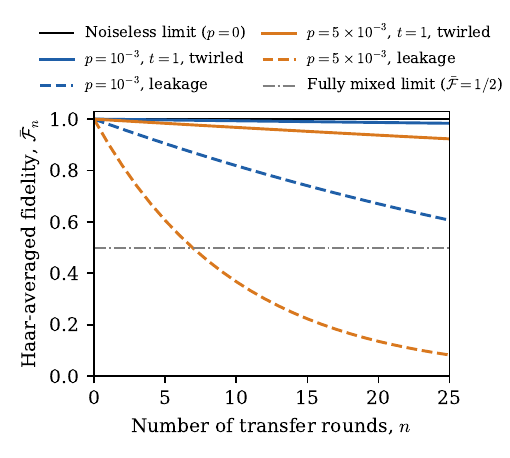}
    \caption{\textbf{Decay of the Haar-averaged transfer fidelity.}
The spin chain has length $L=30$, with local fault probabilities $p=10^{-3}$
(blue) and $p=5\times10^{-3}$ (orange). The black horizontal line marks
the noiseless limit ($p=0$). The solid blue and orange curves show
trace-preserving compressed noise, Eq.~\eqref{eq:Fbar-closed}, for
background-preserving dephasing faults with independent per-round logical
twirling, for which Eq.~\eqref{eq:qeps-bound} gives $q\epsilon=4p/3$.
They decay toward the fully mixed limit $\bar{\mathcal{F}}=1/2$ (gray
dash-dotted line). Without twirling,
dephasing gives $\bar{\mathcal{F}}^{[n]}_{k_{\rm in}}=[2+(1-2p)^n]/3\to2/3$.
The dashed curves show the projected fidelity~\eqref{eq:Fbar-dep}
for symmetric Pauli (depolarizing, $\eta=4/3$) faults. For these faults
the projected fidelity lower-bounds the unprojected fidelity
(Proposition~\ref{prop:no-return-bound}). The dashed curves decay toward
zero with background survival $R_\kappa=(1-2p/3)^{L-1}$ per round.
For the open-chain realization of Appendix~\ref{sec:example-global},
the usable interface positions $3\leq k\leq L-2$ give a maximum of
25 transfer rounds at $L=30$.}
    \label{fig:fidelity_decay}
\end{figure}

For homogeneous $q,t,\epsilon$, the projected sector
$\mathcal J^{{\rm P}[n|m;\,\bm C]}_{V_{k_{\rm in}}}$ averages to
$\binom{n}{m}(t\mathcal D_\epsilon)^m$ by
Eq.~\eqref{eq:twirl-composition}. The full projected fidelity in
Eq.~\eqref{eq:Fbar-inhomogeneous} becomes
\begin{equation}
\label{eq:Fbar-closed-leakage}
    \bar{\mathcal F}^{{\rm P}[n]}_{k_{\rm in},{\rm twirl}}
    =\frac12\bigl\{[1-q(1-t)]^n
                     +[1-q(1-t(1-\epsilon))]^n\bigr\}.
\end{equation}
In the trace-preserving homogeneous case $t=1$ the projection is
unnecessary, and every ordered history of $m$ faulty rounds
contributes the same map after averaging,
\begin{equation}
\label{eq:Jn-m-hom}
    \E_{\bm C}[\mathcal J^{[n|m;\,\bm C]}_{V_{k_{\rm in}}}]
    =\binom{n}{m}\mathcal D_\epsilon^m.
\end{equation}
Indeed, the action on the trace and traceless components yields
\begin{equation}
\label{eq:Lambda-m}
    \mathcal D_\epsilon^m(X)=(1-\epsilon)^m X
      +[1-(1-\epsilon)^m]\Tr(X)\frac{I_{\rm log}}{2}.
\end{equation}
Thus the trace contribution of a single history is
\begin{equation}
\label{eq:trace-combined}
    \frac{\Tr[\mathcal D_\epsilon^m(I_{\rm log})]
                +\Trs(\mathcal D_\epsilon^m)}{6}
    =\frac{1+(1-\epsilon)^m}{2}.
\end{equation}
Writing $\bar{\mathcal F}_n$ for the Haar- and frame-averaged
transfer fidelity at fixed $k_{\rm in}$, the binomial sum of
Eq.~\eqref{eq:Jn-qv} gives
\begin{align}
    \bar{\mathcal F}_n
    &=\sum_{m=0}^n\binom{n}{m}q^m(1-q)^{n-m}
       \frac{1+(1-\epsilon)^m}{2}
       \label{eq:Fbar-binomial}\\
    &=\frac{1+(1-q\epsilon)^n}{2}.
       \label{eq:Fbar-closed}
\end{align}
This is also the $t=1$ limit of Eq.~\eqref{eq:Fbar-closed-leakage}.
The per-round infidelity is $q\epsilon/2$, as in the qubit
randomized-benchmarking decay~\cite{Magesan2011,Magesan2012}.
Appendix~\ref{sec:choi-fidelity} recovers the same formulas from
the Choi representation.

For $0<q\epsilon\leq1$, Eq.~\eqref{eq:Fbar-closed} decreases
monotonically towards $1/2$ as $n$ grows. With $1<q\epsilon\leq4/3$,
the contraction is negative and the fidelity oscillates about $1/2$
as it converges. The noiseless limit gives unit fidelity. For the
leaky law~\eqref{eq:Fbar-closed-leakage} at $q>0$, $t<1$ makes
both contraction factors smaller than one in magnitude and the
fidelity vanishes at long times. These iteration limits apply
when the operational depth can grow without the open-chain constraint
$n\leq L-k_{\rm in}$.

\begin{figure}[!t]
    \centering
    \includegraphics[width=1.0\columnwidth]{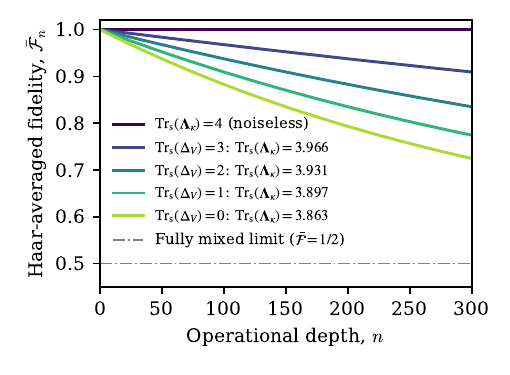}
    \caption{\textbf{Decay of the Haar-averaged transfer fidelity under logical twirling.}
The curves show $\bar{\mathcal{F}}_n$ from Eq.~\eqref{eq:Fbar-closed}
for a spin chain of length $L=30$. The local fault map
$\Delta_V$ is selected with probability $p=2\times10^{-3}$. For trace-preserving compressed noise, the logical
depolarizing parameter $\epsilon$ is set by the super-operator trace of
the compressed faulty-round map
(Sec.~\ref{sec:twirling_justification}). This trace is
$\Trs(\bm{\Lambda}_{\kappa})=4-(p/q)[4-\Trs(\Delta_V)]$ by
Eqs.~\eqref{eq:qeps-bound} and~\eqref{eq:epsilon-exact}, with a minimum
of approximately $3.863$ and a maximum of $4$ for the plotted parameters. The curves correspond to
$\Trs(\Delta_V)=4,3,2,1,0$, or
$\epsilon_{\rm loc}=0,\tfrac13,\tfrac23,1,\tfrac43$, respectively.
The value $\Trs(\bm{\Lambda}_\kappa)=4$ gives unit fidelity, and
$\Trs(\Delta_V)=0$ gives the largest damage, $q\epsilon=4p/3$. The gray dash-dotted line marks the
fully mixed limit $\bar{\mathcal{F}}=1/2$. The horizontal axis uses $n$
for operational depth, up to 300 rounds as in gate compilation
(Sec.~\ref{sec:gate-compilation}) or a cyclic realization.}
    \label{fig:twirled_fidelity}
\end{figure}

\paragraph*{Twirled versus untwirled transfer.}
We compare the two projected protocols when the local logical
channel $\Phi_V$ is the same in every round. Let $T$ be its Bloch
matrix as in Eq.~\eqref{eq:Fbar-untwirled}, and $\bm\tau$ its displacement
vector (Appendix~\ref{subappendixCHOI}).
Let $\lambda_1,\lambda_2,\lambda_3$ be the eigenvalues of $T$,
with algebraic multiplicity, and let
\begin{equation}
\label{eq:mean-eig}
    \bar\lambda := \tfrac13\Tr T
    = \tfrac13(\lambda_1+\lambda_2+\lambda_3)
    = 1-p\epsilon_{\rm loc}
\end{equation}
be their mean, where $\epsilon_{\rm loc}=[4-\Trs(\Delta_V)]/3$
as in Eq.~\eqref{eq:qeps-bound}. The Clifford twirl replaces
$(T,\bm\tau)$ by $(\bar\lambda I_3,\bm 0)$
(Appendix~\ref{sec:twirl-bound-proof}). The twirled projected fidelity is
\begin{equation}
\label{eq:Fbar-twirled-R}
    \bar{\mathcal F}^{{\rm P}[n]}_{k_{\rm in},{\rm twirl}}
    = \frac{\prod_{s=1}^{n} R_{k_s}}{2}\Bigl[1 + \bar\lambda^{\,n}\Bigr],
\end{equation}
which is Eq.~\eqref{eq:Fbar-inhomogeneous} with
$1-q_s(1-t_s)=R_{k_s}$ and $1-q_s[1-t_s(1-\epsilon_s)]=R_{k_s}\bar\lambda$,
from Eqs.~\eqref{eq:PhiV-def} and~\eqref{eq:Phik-exact}.
Equations~\eqref{eq:Fbar-untwirled}
and~\eqref{eq:Fbar-twirled-R} share the survival prefactor and differ
in the logical factor, $\tfrac13\Tr(T^n)$ versus $\bar\lambda^n$.

\begin{proposition}[Comparison of projected transfer fidelities]
\label{prop:twirl-bound}
For a common local logical channel $\Phi_V$ and every $n\geq 1$,
the untwirled and twirled projected fidelities satisfy
\begin{equation}
\label{eq:twirl-gap}
    \bar{\mathcal F}^{{\rm P}[n]}_{k_{\rm in}} - \bar{\mathcal F}^{{\rm P}[n]}_{k_{\rm in},{\rm twirl}}
    = \frac{\prod_{s=1}^{n} R_{k_s}}{6}
       \sum_{j=1}^{3}\bigl(\lambda_j^n-\bar\lambda^n\bigr).
\end{equation}

\begin{enumerate}
    \item[(i)] For $n=1$ the difference vanishes for every local channel.
    \item[(ii)] If the eigenvalues of $T$ are real and non-negative, then for every $n\geq 2$
    \begin{equation}
    \label{eq:twirl-gap-bounds}
    \begin{aligned}
        \tbinom{n}{2}\lambda_{\min}^{\,n-2}v_\lambda
        &\leq
        \frac{2\bigl(\bar{\mathcal F}^{{\rm P}[n]}_{k_{\rm in}}
              -\bar{\mathcal F}^{{\rm P}[n]}_{k_{\rm in},{\rm twirl}}\bigr)}{\prod_s R_{k_s}}\\
        &\leq \tbinom{n}{2}\lambda_{\max}^{\,n-2}v_\lambda,
    \end{aligned}
    \end{equation}
    where $v_\lambda:=\tfrac13\sum_j(\lambda_j-\bar\lambda)^2$
    is the variance of the Bloch contraction factors. In particular, $\bar{\mathcal F}^{{\rm P}[n]}_{k_{\rm in}} \geq \bar{\mathcal F}^{{\rm P}[n]}_{k_{\rm in},{\rm twirl}}$, with equality (for $\prod_sR_{k_s}>0$) if and only if $\lambda_1=\lambda_2=\lambda_3$. Eqs.~\eqref{eq:twirl-gap-bounds} and~\eqref{eq:twirl-gap-n2} assume $\prod_sR_{k_s}>0$; if $\prod_sR_{k_s}=0$ both projected fidelities vanish.
    \item[(iii)] For $n=2$ and an arbitrary local channel,
    \begin{equation}
    \label{eq:twirl-gap-n2}
    \begin{aligned}
        \frac{2\bigl(\bar{\mathcal F}^{{\rm P}[2]}_{k_{\rm in}}
              -\bar{\mathcal F}^{{\rm P}[2]}_{k_{\rm in},{\rm twirl}}\bigr)}{R_{k_1}R_{k_2}}
        &= \frac13\sum_j\bigl(\mathrm{Re}\,\lambda_j-\bar\lambda\bigr)^2\\
        &\quad - \frac13\sum_j\bigl(\mathrm{Im}\,\lambda_j\bigr)^2 .
    \end{aligned}
    \end{equation}
\end{enumerate}
\end{proposition}
The proof is given in Appendix~\ref{sec:twirl-bound-proof}.
The spectral hypothesis of part (ii) is met by a broad class of
physical faults.

\begin{corollary}
\label{cor:twirl-bound}
Let $\mu_1,\mu_2,\mu_3$ be the eigenvalues of the Bloch matrix $T_{\Delta_V}$ of the fault channel. If they are real, then $\lambda_j = 1-p+p\,\mu_j \in [1-2p,\,1]$, and $\bar{\mathcal F}^{{\rm P}[n]}_{k_{\rm in}} \geq \bar{\mathcal F}^{{\rm P}[n]}_{k_{\rm in},{\rm twirl}}$ holds for all $n$ whenever $p\leq 1/2$, and for all $p$ when $n$ is even. The spectrum of $T_{\Delta_V}$ is real, in particular, for (a) every Pauli fault channel, including bit flip, dephasing and depolarizing faults; (b) every fault channel with Hermitian Kraus operators; and (c) phase-covariant faults without a coherent rotation, such as amplitude damping and generalized amplitude damping.
\end{corollary}

At fixed $\bar\lambda$ and for $n\geq2$, the isotropic
matrix $\bar\lambda I_3$ minimizes the logical factor in
Eq.~\eqref{eq:Fbar-untwirled} among channels with real nonnegative
Bloch eigenvalues. Twirling attains this minimum at fixed survival.
In the untwirled iid model this need not be possible, since the
same physical channel determines both $T$ and $R_\kappa$. The bounds in
Eq.~\eqref{eq:twirl-gap-bounds} are linear in the eigenvalue variance
$v_\lambda$. With a non-negative spectrum, the untwirled Bloch term
scales as $\lambda_{\max}^n$ and the twirled term as $\bar\lambda^n$.

For dephasing faults, $R_{k_s}=1$ and $T=\mathrm{diag}(1-2p,1-2p,1)$.
For $0<p<1$, the untwirled fidelity tends to $2/3$ and the twirled
fidelity tends to $1/2$.

Proposition~\ref{prop:no-return-bound} also applies to each
realization of the logical Clifford frames. The physical frames
preserve the WFS block and its complement, so conjugation preserves
both alternatives in Eqs.~\eqref{eq:non-splitting}
and~\eqref{eq:non-splitting2}. The bounds therefore hold after averaging
over frames and logical inputs.

For background-incoherent noise with a common local Bloch matrix
$T$, suppose its eigenvalues are real and nonnegative, or real
with $n$ even (Corollary~\ref{cor:twirl-bound}). Then
\begin{equation}
\label{eq:chain-of-bounds}
    \bar{\mathcal F}^{[n]}_{k_{\rm in}}
    \;\geq\;
    \bar{\mathcal F}^{{\rm P}[n]}_{k_{\rm in}}
    \;\geq\;
    \bar{\mathcal F}^{{\rm P}[n]}_{k_{\rm in},{\rm twirl}}.
\end{equation}
The first inequality is Proposition~\ref{prop:no-return-bound}
applied to the untwirled protocol. The second uses the comparison
of the projected fidelities in Proposition~\ref{prop:twirl-bound}
and Corollary~\ref{cor:twirl-bound}. The first gap is bounded by
$1-r^{(n-1)}_{k_{\rm in}}$ [Eq.~\eqref{eq:no-return-bound-average}], and the second is given by
Eq.~\eqref{eq:twirl-gap}.
The bound holds for any allowed extensions of the shifts $U_k$.

To evaluate the bound in Eq.~\eqref{eq:chain-of-bounds}
for background-incoherent noise satisfying the above spectral
condition, perform separate one-shift experiments
starting at each $k_s$. Prepare the background $\ket{B^{(k_s)}}$
and choose the logical input uniformly from the six Pauli eigenstates.
Their second moment is the Haar moment in Eq.~\eqref{haaraverage}~\cite{Bowdrey2002}.
The fraction of trials with the correct background at $k_s+1$ estimates
$R_{k_s}$. The fraction of all trials that also pass the test for the
input state estimates $\bar{\mathcal F}^{[1]}_{k_s}$.
For one shift the projected and ordinary
fidelities coincide, so Eq.~\eqref{eq:Fbar-untwirled} gives
$2\bar{\mathcal F}^{[1]}_{k_s}-R_{k_s}=R_{k_s}\bar\lambda$.
Substituting into Eq.~\eqref{eq:Fbar-twirled-R} gives
\begin{equation}
\label{eq:single-shift-inference}
\begin{aligned}
 \bar{\mathcal F}^{[n]}_{k_{\rm in}}
 &\geq \bar{\mathcal F}^{{\rm P}[n]}_{k_{\rm in},{\rm twirl}}\\
 &=\frac12\left[\prod_{s=1}^n R_{k_s}
   +\prod_{s=1}^n\bigl(2\bar{\mathcal F}^{[1]}_{k_s}-R_{k_s}\bigr)\right].
\end{aligned}
\end{equation}
Thus one can use the same data for different transfer distances
without applying Clifford gates or interrupting the transfer,
provided the noise model independently justifies both assumptions.
For finite samples see Appendix~\ref{sec:twirl-bound-proof}.

\section{In-place gate compilation under sequential pulses}
\label{sec:gate-compilation}

Thus far, the operational task has been the \textit{spatial transfer} of an encoded qubit along the chain: the shifts $\mathcal U_k$ move the interface from $k_{\rm in}$ to $k_{\rm fin}=k_{\rm in}+n$. We now consider a distinct but closely related primitive, namely the \textit{in-place implementation} of an arbitrary target single-qubit gate $\Gtar\in \mathrm{SU}(2)$ on the logical qubit at a fixed site $k$, without spatial displacement. We show that the same closed-form fidelity law~\eqref{eq:Fbar-closed} governs this process under the noise assumptions stated below, with the transfer depth $n$ replaced by the number of global pulses $r$ used in the gate synthesis.

This correspondence reveals a structural universality of the analytical framework. Both state transfer and gate compilation reduce to sequential noisy operations acting on a two-dimensional logical subspace.

\subsection{Gate synthesis via global pulse sequences}
\label{sec:gate-synthesis}

There are cases in which these well-formed states are quite relevant, as for instance the architectures introduced in Refs.~\cite{menta2024globally, cioni2024conveyorbelt, menta2025building, aiudi2026, menta2026global, abedi2026mitigating, Riccardi:2026efm, cesa2023}, in which direct local addressing of an individual lattice site is unavailable by construction. Then, a target logical gate $\Gtar$ must therefore be synthesized as the compressed action of a finite sequence of $r$  unitary pulses $\{W_s\}_{s=1}^r$ drawn from a fixed set of available controls, acting on an extensive number of qubits. Each $W_s \in \mathrm{U}(\mathcal{H})$ is a global unitary operator acting on
the full many-body Hilbert space. The cumulative restriction of the sequence to the well-formed subspace $\mathcal{H}_k$ at site $k$ reproduces $\Gtar$. Formally, we require
\begin{align}
\label{eq:gate-synthesis-condition}
    &V_k^\dagger \!\left(\prod_{s=1}^r W_s\right)\! V_k
    = g_r \cdots g_1 = \Gtar, \\
    &g_s := V_k^\dagger W_s V_k \in \mathrm{SU}(2), \nonumber
\end{align}
where the product is time ordered from right to left, $\prod_{s=1}^r W_s := W_r \cdots W_1$. Each pulse $W_s$ is designed to preserve the well-formed structure of the state at site $k$, satisfying the \textit{in-place intertwining relation}
\begin{equation}
\label{eq:in-place-intertwining}
    W_s V_k = V_k\, g_s,
    \qquad \forall\, s \in [r].
\end{equation}
This is the in-place analogue of Eq.~\eqref{eq:ideal-transfer}: rather than shifting the interface to the next site, the pulse $W_s$ acts within $\mathcal{H}_k$ as the logical rotation $g_s$, while the background domains $\ket{L^{(k)}}$ and $\ket{R^{(k)}}$ remain invariant. Although each $W_s$ acts globally on all $L$ physical qubits, its net action on the encoded qubit is the desired $g_s$. We take Eq.~\eqref{eq:in-place-intertwining} as an explicit hypothesis on the pulse design. A composite pulse sequence with a net ideal action satisfying Eq.~\eqref{eq:in-place-intertwining} counts as one modeled operation. The noise accumulated within the sequence must satisfy the assumed round model for the pulse-count law to apply.

\subsection{Noisy gate-compilation channel}
\label{sec:noisy-compilation}

In the stroboscopic noise model of Sec.~\ref{sec:noise-model}, one round
of the iid noise map $\bm{\Phi}$ precedes each pulse $W_s$, whose
channel is $\mathcal W_s(X):=W_s X W_s^\dagger$.
The noisy gate-compilation channel for the full $r$-pulse sequence is
\begin{equation}
\label{eq:gate-channel}
    \mathcal{G}_r
    := (\mathcal{W}_r \circ \bm{\Phi})\circ \cdots \circ (\mathcal{W}_1 \circ \bm{\Phi}),
\end{equation}
and the corresponding ideal noiseless channel is $\mathcal{G}_r^{\rm id} := \mathcal{W}_r \circ \cdots \circ \mathcal{W}_1$. In direct analogy with the pulled-back map $\mathcal J^{[n]}_{k_{\rm in}}$ of Sec.~\ref{sec:haar-avg}, we define the \textit{pulled-back error channel} for gate compilation:
\begin{equation}
\label{eq:Kr-def}
    \mathcal{K}_r
    := \bigl(\mathcal G_r^{\rm id}\bigr)^{-1}\circ\mathcal G_r.
\end{equation}
By construction, $\mathcal{K}_r$ reduces to the identity super-operator in the noiseless limit. The isometrically compressed version of this map is defined in exact analogy with Eq.~\eqref{eq:isometric-compression}:
\begin{equation}
\label{eq:Kr-compressed}
    \mathcal K^{[r]}_{V_k}
    :=\mathcal V_k^\dagger\circ\mathcal K_r\circ\mathcal V_k.
\end{equation}
In the projected protocol we insert $\mathcal P^{(k)}$ after each
pulse at the fixed site $k$. We denote the corresponding compressed
pulled-back map by $\mathcal K^{{\rm P}[r]}_{V_k}$.
For a Haar-random logical input
\begin{equation}
\label{eq:haar-input-gate}
    \rho=\ket{\psi}\bra{\psi},
    \qquad \ket{\psi}\sim\mu_{\rm H},
\end{equation}
as in Sec.~\ref{sec:haar-avg}, the sample fidelity is
$\mathcal F_r(\psi;\Gtar)=\Tr[\rho\,\mathcal K^{[r]}_{V_k}(\rho)]$.
Its Haar average is
$\bar{\mathcal F}_r^{\,\Gtar}=\mathbb E_{\rm H}[\mathcal F_r(\psi;\Gtar)]$.
Since the pullback removes the ideal target action, this is the
average gate fidelity of the compiled operation. Substituting
$\mathcal K^{{\rm P}[r]}_{V_k}$ gives the corresponding projected
fidelity and its average $\bar{\mathcal F}_r^{\,\Gtar,{\rm P}}$.
For randomized compiling these averaged fidelities also include the
ensemble average over the independent Clifford frames
(Sec.~\ref{sec:twirling_justification}).

\subsection{From \texorpdfstring{$q$}{q}-expansion, isometric reduction, and universality to compilation}
\label{sec:gate-q-expansion}

The faulty-round decomposition of $\bm{\Phi}$ gives a $q$-expansion of
$\mathcal K^{[r]}_{V_k}$ in the sectors $\mathcal K^{[r|m]}_{V_k}$, as in
Eq.~\eqref{eq:Jn-qv} for transfer. Each sector sums the histories
$\mathcal K^{[r|m;\,s_1,\ldots,s_m]}_{V_k}$ with
$1\leq s_1<\cdots<s_m\leq r$. We use the superscript $\mathrm P$
for both the sector and its histories in the projected protocol.
Each projected history is a composition of $m$ conjugated
insertions of the compressed faulty-round map
$\bm{\Lambda}_k=\mathcal V_k^\dagger\circ\bm{\Lambda}\circ\mathcal V_k$.
The projected and unprojected histories coincide when this map is
trace preserving or when leaked population cannot return.
For $m=1$ at step $s$,
\begin{equation}
\label{eq:Kr-single-error}
    \mathcal K^{{\rm P}[r|1;\,s]}_{V_k}(X)
    = G_{s-1}^\dagger\,\bm{\Lambda}_{k}\!\bigl(G_{s-1}\,X\,G_{s-1}^\dagger\bigr)\,G_{s-1}.
\end{equation}
Here $G_s := g_s \cdots g_1$ (with $G_0=I_{\rm log}$) denotes the partial
logical product of the first $s$ pulses; since in
Eq.~\eqref{eq:gate-channel} the noise round {\it precedes} pulse $s$,
the error at step $s$ is conjugated by the rotation $G_{s-1}$
accumulated up to the previous pulse.
We see immediately that at $m=1$ the error insertion appears as a unitary conjugation of the compressed noise map, reminiscent of a single twirl element.
For $m=2$ at steps $s_1<s_2$:
\begin{align}
\label{eq:Kr-double-error}
    &\mathcal K^{{\rm P}[r|2;\,s_1,s_2]}_{V_k}(X) \nonumber\\
    &\;\;= G_{s_2-1}^\dagger\,\bm{\Lambda}_{k}\!\Bigl[
    \tilde{G}_{s_2 s_1}\,
    \bm{\Lambda}_{k}\!\bigl(G_{s_1-1}X G_{s_1-1}^\dagger\bigr)\,
    \tilde{G}_{s_2 s_1}^\dagger
    \Bigr]G_{s_2-1}, \\
     &\tilde{G}_{s_2 s_1} := g_{s_2-1}\cdots g_{s_1}
     = G_{s_2-1}\,G_{s_1-1}^\dagger. \nonumber
\end{align}
Equations~\eqref{eq:Kr-single-error} and~\eqref{eq:Kr-double-error}
show how the partial products $G_s$ enter the error map. For a
single insertion the conjugation by $G_{s-1}$ leaves the Haar
average unchanged. For two insertions the intervening rotation
$\tilde G_{s_2s_1}$ can change the relative orientation of the noise
axes. Two decompositions of $\Gtar$ of the same length can thus give
different fidelities.

The key observation, which is formally stated in Proposition~\ref{prop:gate-universality}, is that randomized compiling removes this apparent
path-dependence at the level of the frame-ensemble average. Once the
ensemble-averaged compressed logical noise takes the depolarizing form
$\mathcal{D}_\epsilon$ of Eq.~\eqref{eq:twirled-depol}, it is invariant
under every logical unitary conjugation:
\begin{equation}
    G^\dagger\mathcal D_\epsilon(GXG^\dagger)G=\mathcal D_\epsilon(X),
    \qquad G\in\mathrm{SU}(2).
\end{equation}
Thus all rotated versions of the same noise insertion become identical in the
pulled-back logical frame. The nontrivial question is whether this collapse
persists beyond a single error, when several noise events are separated by
different partial products of the compiled gate.
\ 
The following proposition answers this question affirmatively. It shows that,
after averaging over the frames, every ordered $m$-error history reduces to
the same effective logical map, namely the $m$-fold composition
$\mathcal{D}_\epsilon^{\,m}$. Consequently, the entire dependence on the
control path disappears: the only remaining information in the $m$-error
sector is the number of ways of placing $m$ noisy rounds among the $r$
pulses, namely $\binom{r}{m}$. This is the technical step that allows the
gate-compilation problem to inherit the same closed-form fidelity law as the
state-transfer problem, with the transfer distance $n$ replaced by the pulse
depth $r$.

\begin{proposition}[Universality of the ensemble-averaged compiled-gate fidelity]
\label{prop:gate-universality}
Suppose the compressed faulty-round map at site $k$ is trace
preserving and the compilation protocol uses independent logical
Clifford frames. Its frame average is
$\bm{\Lambda}_{k,\rm twirl}=\mathcal D_\epsilon$ with
$\epsilon=\epsilon_k$, as in Eq.~\eqref{eq:twirled-depol}.
For a frame realization $\bm C=(C_1,\ldots,C_r)$, let
$\mathcal K^{[r|m;\,s_1,\ldots,s_m;\,\bm C]}_{V_k}$ denote the
$m$-fault history at ordered positions $1\leq s_1<\cdots<s_m\leq r$.
The notation $\mathcal K^{[r|m;\,\bm C]}_{V_k}$ denotes the sum of
these histories. In the compositions of
Eqs.~\eqref{eq:Kr-single-error}--\eqref{eq:Kr-double-error},
each insertion $\bm{\Lambda}_k$ is replaced by
$\bm{\Lambda}_{k,C_{s_j}}(X)
=C_{s_j}^\dagger\bm{\Lambda}_k(C_{s_j}XC_{s_j}^\dagger)C_{s_j}$.
Under trace preservation these are the unprojected histories as well.
For every $m\in[r]$ and every ordered sequence,
\begin{equation}
\label{eq:gate-universality}
    \E_{\bm{C}}\bigl[\mathcal K^{[r|m;\,s_1,\ldots,s_m;\,\bm C]}_{V_k}\bigr]
    = \bm{\Lambda}_{k,\rm twirl}^{\,m}
    = \mathcal{D}_\epsilon^{\,m},
\end{equation}
independently of $\Gtar$, the pulse decomposition, and the temporal positions of the errors. Consequently, the ensemble-averaged $m$-error sector sums to
\begin{equation}
    \E_{\bm{C}}\bigl[\mathcal K^{[r|m;\,\bm C]}_{V_k}\bigr]
    = \binom{r}{m}\,\mathcal{D}_\epsilon^{\,m}.
\end{equation}
\end{proposition}

\begin{proof}
Fix the ordered fault positions $(s_1,\ldots,s_m)$. Frames at fault-free
rounds cancel exactly against their compiled corrections. By linearity of composition in each slot and independence of the frames, the ensemble average factorizes over the insertions, as in Eq.~\eqref{eq:twirl-composition}: each frame-conjugated insertion averages separately to $\E_{C}[\bm{\Lambda}_{k,C}] = \bm{\Lambda}_{k,\rm twirl} = \mathcal{D}_\epsilon$, while the deterministic partial products $G_s$ interleaving the insertions are unaffected. Unitary invariance of $\mathcal D_\epsilon$ then removes each conjugation,
so the composition reduces to $\mathcal D_\epsilon^{\,m}$ as in
Eq.~\eqref{eq:Lambda-m}, independent of the $G_s$ and hence of $\Gtar$ and its factorization. The second statement follows because the $\binom{r}{m}$ ordered fault placements contribute identically after the average.
\end{proof}

Under the assumptions of Proposition~\ref{prop:gate-universality},
the Haar- and frame-averaged gate fidelity follows from
Eq.~\eqref{eq:Fbar-closed} with $n$ replaced by $r$,

\begin{equation}
\label{eq:gate-fidelity-closed}
    \bar{\mathcal{F}}_r^{\Gtar}
    = \frac{1+(1-q\epsilon)^r}{2}.
\end{equation}

The structural identity between~\eqref{eq:Fbar-closed} and~\eqref{eq:gate-fidelity-closed} reveals that both protocols are governed by the same master formula:

\begin{equation}
\label{eq:master-fidelity}
    \bar{\mathcal{F}}_{\rm op}
    = \frac{1+(1-q\epsilon)^{n_{\rm op}}}{2},
\end{equation}

where $n_{\rm op} = n$ for state transfer and $n_{\rm op} = r$ for
gate compilation. With leakage at the fixed compilation site, write
$t=t_k$ and $\epsilon=\epsilon_k$. The same frame averaging applies
to the projected histories with $t\mathcal D_\epsilon$ in place of
$\mathcal D_\epsilon$. The homogeneous projected gate fidelity
$\bar{\mathcal F}_r^{\,\Gtar,{\rm P}}$ follows from
Eq.~\eqref{eq:Fbar-closed-leakage} with $n$ replaced by $r$, and equals
the unprojected gate fidelity under the multi-round no-return
condition. With trace-preserving compression, the average fidelity is \textit{gate-independent} at a fixed pulse count $r$ and fixed noise parameters. For $0\leq q\epsilon\leq1$ the fidelity is nonincreasing
in $r$. Let $r_{\rm min}(\Gtar)$ be the minimum pulse count among
independently twirled implementations of $\Gtar$ using the available
controls. Frame changes are either absorbed into the pulses without
changing their noise cost or included in the count. Provided all
counted pulses obey the same round model with common $(q,\epsilon)$,
the maximum fidelity within this class is
\begin{equation}
\label{eq:best-compilation-fidelity}
    \bar{\mathcal{F}}_{\rm max}^{\Gtar}
    = \frac{1+(1-q\epsilon)^{r_{\rm min}(\Gtar)}}{2}.
\end{equation}
When $q\epsilon > 1$, the depolarizing contraction factor $1-q\epsilon$ is negative and the fidelity exhibits even--odd oscillations about $1/2$; in that orientation-reversing regime, the minimum pulse count need not maximize the fidelity. In the weak-noise regime $n_{\rm op}\,q\epsilon\ll 1$, the master formula simplifies to
\begin{equation}
    \bar{\mathcal{F}}_{\rm op}
    \approx 1 - \frac{n_{\rm op}\,q\epsilon}{2},
\end{equation}
making explicit that the leading fidelity loss is linear in both the operational depth and the effective noise strength.

\begin{figure}[t]
\centering
\begin{overpic}[width=\columnwidth]{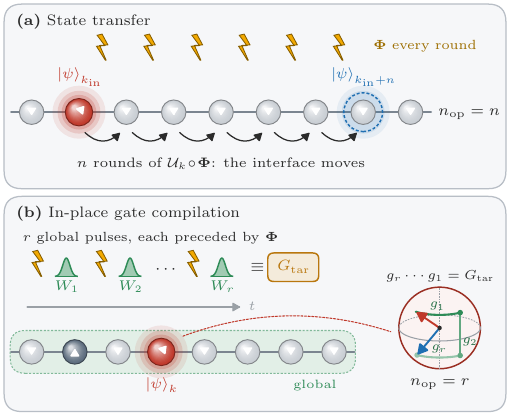}
  \put(60.3,33.6){\makebox(0,0){\tiny ideal action}}
\end{overpic}
\caption{\textbf{Unified view of transfer and gate-compilation protocols.}
Both reduce to $n_{\rm op}$ sequential noisy rounds acting on a
two-dimensional logical subspace, yielding the fidelity
law~\eqref{eq:master-fidelity}.
\textit{(a) State transfer.} Each round applies the noise $\bm{\Phi}$
(bolts) followed by the one-site shift $\mathcal{U}_k$. The $n$ shifts
move the interface from $k_{\rm in}$ to $k_{\rm in}+n$ through
the $\psi$-independent background, so $n_{\rm op}=n$.
\textit{(b) In-place gate compilation.} Each noise round precedes a
global pulse $W_s$, which acts on the whole chain (green band) and
implements a logical rotation $g_s$ at the fixed site $k$.
The equivalence to $\Gtar$ denotes the ideal logical
action $g_r\cdots g_1=\Gtar$ (Bloch sphere),
so $n_{\rm op}=r$. In both cases the frame- and Haar-averaged fidelity
depends only on $n_{\rm op}$ and the noise parameters $(q,\epsilon)$, for
trace-preserving ($t=1$) compressed noise with independent per-round
logical twirling.}
\label{fig:unified-protocols}
\end{figure}

\paragraph{Cross-protocol concatenation.}
Consider $n$ transfer steps followed by $r$ compilation pulses with
independent logical twirling of each round. When the compressed rounds
are trace preserving and share the same $(q,\epsilon)$ in both segments,
the contraction factors multiply and Eq.~\eqref{eq:master-fidelity}
gives the total fidelity with $n_{\rm op}=n+r$,
\begin{equation}
\label{eq:concatenated-fidelity}
    \bar{\mathcal{F}}_{\rm total}
    = \frac{1+(1-q\epsilon)^{n+r}}{2}.
\end{equation}
When the parameters are constant within each segment but differ
between segments, let $(q_{\rm T},\epsilon_{\rm T})$ describe
transfer and $(q_{\rm G},\epsilon_{\rm G})$ describe compilation.
The trace-preserving fidelity is then
$\bar{\mathcal{F}}_{\rm total}
= \tfrac{1}{2}\bigl[1 + (1-q_{\rm T}\epsilon_{\rm T})^{n}\,
(1-q_{\rm G}\epsilon_{\rm G})^{r}\bigr]$,
a two-segment case of Eq.~\eqref{eq:Fbar-inhomogeneous}.
With leakage, the full two-product expression in
Eq.~\eqref{eq:Fbar-inhomogeneous} applies under per-round projection or
no return throughout the concatenated protocol. Figure~\ref{fig:unified-protocols}
illustrates both primitives.

\begin{table*}[t]
\centering
\renewcommand{\arraystretch}{1.25}
\begin{tabular}{l c c c c l}
\hline\hline
{Platform} 
& {$p$ used} 
& {$L$ used} 
& {$\epsilon$ used} 
& {$\bar{\mathcal{F}}_{10}$} 
& {Benchmarks and noise studies} \\
\hline
{Neutral atoms / optical tweezers}
& {$2\times 10^{-3}$}
& {$30$}
& {$0.046$}
& {$0.987$}
& {coherence, imaging, and transport benchmarks~\cite{manetsch2025tweezer}} \\

{Trapped ions}
& {$5\times 10^{-4}$}
& {$20$}
& {$0.067$}
& {$0.997$}
& {laser-driven gates and spontaneous emission~\cite{bruzewicz2019trapped,leung2023spontaneous}} \\

{NV-centre arrays}
& {$3\times 10^{-3}$}
& {$10$}
& {$0.135$}
& {$0.980$}
& {diamond-register control and NV spin dephasing~\cite{childress2013diamond,abobeih2022fault,shinei2025nv}} \\

{Semiconductor spin qubits}
& {$10^{-3}$}
& {$20$}
& {$0.067$}
& {$0.993$}
& {single- and two-qubit gate fidelities in silicon devices~\cite{huang2024spin,steinacker2025silicon}} \\

{Conveyor-belt atom transport}
& {$10^{-3}$}
& {$30$}
& {$0.045$}
& {$0.993$}
& {coherent atom transport and tweezer-transfer modelling~\cite{manetsch2025tweezer,cicali2025transport}} \\
\hline\hline
\end{tabular}
\caption{Illustrative working points for ten noisy operations. The
trace-preserving, independently twirled model uses $q=1-(1-p)^L$ and
$\epsilon=4p/(3q)$, the upper bound at $t=1$ in
Eq.~\eqref{eq:qeps-bound}. Equation~\eqref{eq:Fbar-closed} then gives
$\bar{\mathcal{F}}_{10}=[1+(1-4p/3)^{10}]/2$. For the NV row ($L=10$),
this depth refers to gate compilation or a cyclic realization, since
the open-chain example of Appendix~\ref{sec:example-global} allows
at most five shifts.}
\label{tab:platforms}
\end{table*}

\section{Physical applications and platform analysis}
\label{sec:applications}

Applying the fidelity laws to a device requires realizing the
well-formed encoding and the shift or in-place gate conditions of
Eqs.~\eqref{eq:ideal-transfer} and~\eqref{eq:in-place-intertwining}.
Table~\ref{tab:platforms} gives illustrative choices of $p$ and $L$ for
five candidate platforms, with published benchmarks and noise studies
as context.

The semiconductor and conveyor-belt rows illustrate the role of chain
length in the reference model. Both use $p=10^{-3}$ and give
$\bar{\mathcal F}_{10}\simeq0.993$. Their different chain lengths change
$q$ and $\epsilon$ individually while their product is $4p/3$ in both
cases. With leakage, both chain length and the background along the
trajectory can affect survival. For example, physical depolarizing faults
of strength $\eta$ on computational-basis product backgrounds give
$R_\kappa=(1-p\eta/2)^{L-1}$ at every interface, as in Eq.~\eqref{defRkdp}.

The single-site round $\Phi_i=(1-p)\mathcal I_i+p\Delta_i$ has average
gate fidelity $F_{\rm loc}$ given by
\begin{equation}
    1-F_{\rm loc}=\frac{p}{6}\bigl[4-\Trs(\Delta_i)\bigr].
\end{equation}
For the traceless Pauli faults of Eq.~\eqref{eq:Pauli-faults}, this gives
$p=\tfrac32(1-F_{\rm loc})$. For a full round with independent traceless
Pauli faults, $q$ equals the process infidelity. If $F_{\rm round}$ is
the average gate fidelity of that round relative to its ideal operation,
then $q=(D+1)(1-F_{\rm round})/D$ with $D=2^L$. In either case,
$p=1-(1-q)^{1/L}$.

Calibration uses a benchmark for the actual pulse or transport step.
Gate measurements in trapped-ion and silicon devices can constrain the
gate error in a round. For atom transport, measuring both survival and
the fidelity conditioned on retention gives separate constraints on the
loss model and the noise acting on the retained atoms.

A round of duration $\tau$ under exponential pure dephasing gives
$p=(1-e^{-\tau/T_2})/2$ for a Pauli $Z$ fault. Exponential energy
relaxation is described by applying the amplitude-damping map every
round ($p=1$), with damping strength $\gamma=1-e^{-\tau/T_1}$.
An initially excited qubit decays with probability $\gamma$ in that
round.

\begin{samepage}
Logical process tomography with survival counts can estimate the full
compressed round $\bm{\Phi}_\kappa$. For known $q>0$,
the conditional map $\bm{\Lambda}_\kappa$ is obtained by rearranging
Eq.~\eqref{eq:PhiV-def}.
Its trace invariants in Eq.~\eqref{eq:t-eps-exact} determine the
faulty-round survival probability $t_\kappa$ and, for $t_\kappa>0$,
the depolarizing parameter $\epsilon_\kappa$ of the twirled map.
Atom loss can be modeled by adding a vacuum erasure level to the
physical site and keeping the logical qubit in its original two-level
block. The projection then tests both the background
and retention of the interface qubit. For state-dependent loss,
$t_\kappa$ in Eq.~\eqref{eq:t-eps-exact} is the survival probability
in a faulty round for input $I_{\rm log}/2$. With independent logical
twirling and per-round projection or no return,
Eq.~\eqref{eq:Fbar-closed-leakage} applies for common
$q,t,\epsilon$.
Equation~\eqref{eq:Fbar-inhomogeneous} covers parameters that vary
along the trajectory.\par
\end{samepage}

\section{Conclusion}
\label{sec:conclusion}

Isometric compression expresses the transfer fidelity of a well-formed
state through the logical block at its moving interface. The Haar
average depends on two traces of the compressed map
[Eq.~\eqref{eq:haar-avg-final}]. The final population in the well-formed
block for a maximally mixed logical input already gives upper and lower
bounds on the average fidelity [Eq.~\eqref{eq:haar-avg-final-bounds}].

For stroboscopic iid product noise, the full compressed round factors
as $\bm{\Phi}_\kappa=R_\kappa\Phi_V$, where $R_\kappa$ is the background
survival probability and $\Phi_V$ is the local logical channel. With
projection after each round, the cumulative survival probability
$r^{(n)}_{k_{\rm in}}$ multiplies the Haar-averaged fidelity of the
repeated local channel $\Phi_V^n$ [Eq.~\eqref{eq:haar-avg-final-P-exact}].
This factorization accounts for position-dependent survival, as in
amplitude damping, where the number of excited background sites can
change along the path [Eq.~\eqref{defradc}]. The projected and
unprojected fidelities coincide when each round preserves the well-formed
block or when multi-round no-return holds. For background-incoherent
noise, the projected fidelity gives a lower bound on the unprojected
fidelity, and the gap is at most $1-r^{(n-1)}_{k_{\rm in}}$
[Eq.~\eqref{eq:no-return-bound-average}].

Averaging over independent logical Clifford frames preserves the
background survival probability and replaces the action of each
round on traceless logical operators by a single factor. This gives a closed-form projected
fidelity even for independent rounds with different noise parameters
[Eq.~\eqref{eq:Fbar-inhomogeneous}]. Under homogeneous, trace-preserving
compression it reduces to $[1+(1-q\epsilon)^n]/2$ for $n$ shifts
[Eq.~\eqref{eq:Fbar-closed}]. For a common local Bloch matrix
with real, nonnegative eigenvalues, the twirled projected fidelity
lower-bounds the untwirled projected fidelity. The same comparison
holds for a real spectrum at even transfer depth. Under background
incoherence, this gives a lower bound on the untwirled unprojected
fidelity [Eq.~\eqref{eq:chain-of-bounds}]. The bound can be
evaluated from the background survival and the average transfer
fidelity measured in separate single-shift trials
[Eq.~\eqref{eq:single-shift-inference}].

The same approach applies to in-place compilation with
encoding-preserving global pulses. At a fixed interface with
trace-preserving compression and independent Clifford frames, the
average gate fidelity depends on the pulse count and the common round
noise parameters alone. The transfer and compilation laws take the same
form, with the number of pulses replacing the number of shifts
[Eq.~\eqref{eq:master-fidelity}]. For $0\leq q\epsilon\leq1$ and equal
noise cost per pulse, a shortest admissible pulse sequence maximizes the
frame-averaged fidelity
[Eq.~\eqref{eq:best-compilation-fidelity}]. Survival measurements and
logical process tomography offer a way to estimate the parameters of
these laws for a given device (Sec.~\ref{sec:applications}).

Extending the iid round model to spatially and temporally correlated
noise would allow for memory effects such as those studied
in non-Markovian models of quantum transport and Brownian
motion~\cite{Pellitteri_transport,pellitteri2026controlling}.
An extension to several moving interfaces, including interfaces
carrying entangled logical states, would broaden the range of transfer
protocols covered by the compression. At the pulse level, combining the
fidelity laws with optimal control would allow the pulse count and the
noise cost of each pulse to be optimized together. Similar reductions
may apply to other many-body channels in which a low-dimensional
logical subsystem propagates through a structured background.

\acknowledgments
RM and VG acknowledge financial support from MUR (Ministero
dell'Universit\`a e della Ricerca) through the PNRR MUR project 
PE0000023-NQSTI. RM  also acknowledges financial support from the European Union (ERC StG ETQO, Grant Agreement No.\ 101165230). FC is an employee of Planckian and a guest professor at LANL.
FC's work was conducted under the auspices of the National Nuclear Security 
Administration of the United States Department of Energy at Los Alamos National 
Laboratory (LANL) under Contract No.\ DE-AC52-06NA25396.

This project was conceived approximately one and a half years ago and has been 
developed and finalized over this period without AI tools.  
We acknowledge the use of LLMs only for assistance in improving the clarity and presentation of the manuscript and the 
figures.

\appendix
\section{Identities and proofs for transfer fidelity}
\label{sec:notation}

For a Hilbert space $\mathcal K$, let $\mathcal L(\mathcal K)$ denote its
linear operators and $\Dens(\mathcal K)$ the positive operators of unit
trace. We use $\rho$ for a logical density operator and
$\varrho_k=\mathcal V_k(\rho)$ for its WFS embedding as in
Eq.~\eqref{varrho}.

\subsection{SWAP and the Haar second moment}
\label{sec:swap-trick}

On two copies of $\mathcal H_{\rm log}$, the SWAP operator is
$S_{12}=\sum_{i,j=0}^{d-1}\ket{i,j}\bra{j,i}$. Expansion in this basis gives
\begin{equation}
\label{eq:swap-trick}
    \Tr[S_{12}(A\otimes B)]=\Tr(AB)
\end{equation}
for $A,B\in\mathcal L(\mathcal H_{\rm log})$, as used in
Eq.~\eqref{eq:haar-avg-final}. For $\rho_\psi=\ket{\psi}\bra{\psi}$ with
$\ket{\psi}$ drawn from the induced Haar measure, the second moment is
\begin{equation}
\label{eq:haar-pure-state}
    \E_{\rm H}[\rho_\psi^{\otimes 2}]
    =\frac{I_{\rm log}\otimes I_{\rm log}+S_{12}}{d(d+1)}.
\end{equation}
Haar invariance makes this average commute with $G\otimes G$ for all
$G\in\mathrm U(d)$. It is supported on the irreducible symmetric
subspace, so it is proportional to the symmetric projector. Unit
trace fixes the coefficient to $2/[d(d+1)]$
\cite{vittorio2011,Mele2024introductiontohaar}.

\subsection{Super-operator trace and the Choi overlap}
\label{subappendixCHOI}
Using  the expansion of $S_{12}$ introduced above,  the quantity \eqref{eq:Fbar-q} can be expressed as 
\begin{align}
\label{eq:superop-trace}
    \Trs(\mathcal C)
    &=\Tr\!\big[S_{12}(\mathcal I_{\rm log}\otimes\mathcal C)
        (S_{12})\big] \\
          &=\sum_{i,j=0}^{d-1}\bra{i}\mathcal C(\ket{i}\bra{j})\ket{j}\nonumber \\
         &= d^2 F_e(\mathcal C).
    \nonumber
\end{align}
Here $F_e$ is the entanglement fidelity for the maximally mixed input,
\begin{equation}
\label{eq:Fe-def}
    F_e(\mathcal C)
    :=\bra{\Omega}\sigma_{\mathcal C}\ket{\Omega}.
\end{equation}
We construct the Choi operator
$\sigma_{\mathcal C}=(\mathcal I_{\rm log}\otimes\mathcal C)
(\ket{\Omega}\bra{\Omega})$ from the 
maximally entangled state 
$\ket{\Omega}=d^{-1/2}\sum_{i=0}^{d-1}\ket{i}\otimes\ket{i}$.
For a CP map $\mathcal C$, $F_e(\mathcal C)$ is nonnegative and
$\Trs(\mathcal C)$ 
 can be  expressed as
\begin{equation}
    \Trs(\mathcal C)=\sum_\mu|\Tr(K_\mu)|^2,
\end{equation}
with $K_\mu$ a Kraus set for $\mathcal C$. 
This equation leads to \eqref{inequalita} by observing that 
\begin{eqnarray}
    \Tr[\mathcal{C}(I_{\rm log})]= \sum_\mu \Tr(K^{\dag}_\mu K_\mu)&\geq& \sum_\mu|\Tr(K_\mu)|^2 /d\nonumber \\
    &=& \Trs(\mathcal C)/d,
\end{eqnarray}
where we applied the Cauchy–Schwarz inequality to the Hilbert--Schmidt scalar product.

For a qubit channel $\mathcal C$, the real displacement vector
$\bm\tau$ and the real $3\times 3$ Bloch matrix $T$ are defined by
\begin{eqnarray}
    \mathcal C\big(I_{\rm log}\big) 
    &=&I_{\rm log}+\bm\tau\cdot\bm\sigma,\\
    {\mathcal C}\big(\bm r\cdot\bm\sigma\big) 
    &=&T\bm r\cdot\bm\sigma,
\end{eqnarray}
where $\bm\sigma$ is the Pauli vector and $\bm r\in\mathbb R^3$
(see, e.g., Ref.~\cite{gargiulo2026pauli}). For two qubits the SWAP
operator takes the form
\begin{equation}
    S_{12}=\frac12\left(I_{\rm log}\otimes I_{\rm log}+\boldsymbol{\sigma}_1\cdot\boldsymbol{\sigma}_2\right),
\end{equation}
so substituting the Pauli expansion in Eq.~\eqref{eq:Fbar-q} gives
\begin{equation}
    \Trs({\mathcal C}^n)=1+\Tr(T^n),
\end{equation}
which we used in Eq. \eqref{eq:Fbar-untwirled}.

\subsection{Trace preservation and the well-formed block}
\label{sec:no-leakage-proof}

For a logical density operator $\rho$, write
$X=\bm{\Lambda}^{(k)}_{k_{\rm in}}(\mathcal V_{k_{\rm in}}(\rho))$,
$P=P_{k_{\rm in}}$ and $Q=I_{\mathcal H}-P$. The pulled-back channel is
CPTP, so $X\geq0$ and $\Tr X=1$. With $\kappa=k_{\rm in}+k$,
Eq.~\eqref{eq:Lambda-V} gives $\Tr[\bm{\Lambda}_\kappa(\rho)]=\Tr(PX)$.
If this trace is one, then
$\Tr(QX)=\Tr[(QX^{1/2})^\dagger QX^{1/2}]=0$. Hence
$QX^{1/2}=0$ and $X=PXP$. Conversely, $X=PXP$ implies that the
compressed output has unit trace. Finally, by Eq.~\eqref{rightproduct},
$PXP=\mathcal V_{k_{\rm in}}(\bm{\Lambda}_\kappa(\rho))$.
The identity on density operators extends by linearity, proving the
equivalence of Eqs.~\eqref{tracepres} and~\eqref{noleakagecondition1}.

\subsection{Projected rounds and the twirling comparison}
\label{sec:twirl-bound-proof}

At interface $k_s=k_{\rm in}+s-1$, the full compressed round is
$\bm{\Phi}_{k_s}=R_{k_s}\Phi_V$ by Eq.~\eqref{eq:Phik-exact}. With
projection after each round, the compressed output becomes the
logical input to the next round because the logical action of each
shift is the identity by Eq.~\eqref{eq:compressed-shift}. Hence
\begin{equation}
\label{eq:appendix-projected-product}
\begin{aligned}
    \mathcal J^{{\rm P}[n]}_{V_{k_{\rm in}}}
    &=\bm{\Phi}_{k_n}\circ\cdots\circ\bm{\Phi}_{k_1}\\
    &=\left(\prod_{s=1}^{n}R_{k_s}\right)\Phi_V^{\,n}.
\end{aligned}
\end{equation}
Equation~\eqref{eq:no-return-condition} gives the same expression
for the unprojected compression under multi-round no-return.
For $T=T_{\Phi_V}$, the two trace terms in
Eq.~\eqref{eq:haar-avg-final-P0} are
\begin{align}
    \Tr[\mathcal J^{{\rm P}[n]}_{V_{k_{\rm in}}}(I_{\rm log})]
    &=2\prod_{s=1}^n R_{k_s},\\
    \Trs(\mathcal J^{{\rm P}[n]}_{V_{k_{\rm in}}})
    &=[1+\Tr(T^n)]\prod_{s=1}^n R_{k_s}.
\end{align}
These give the untwirled projected fidelity in Eq.~\eqref{eq:Fbar-untwirled}.

A Clifford frame $C$ induces a rotation $O_C$ of the cube. It conjugates
the Bloch data $(T,\bm\tau)$ of $\Phi_V$ to
$(O_C^\top T O_C,O_C^\top\bm\tau)$. The mean matrix commutes with all
cube rotations, so irreducibility gives $\bar\lambda I_3$, with
$\bar\lambda=\Tr T/3$. The mean shift is zero since no nonzero vector
is fixed by every rotation. Independence of the frames in
Eq.~\eqref{eq:twirl-composition} then replaces $\Phi_V^{\,n}$ in
Eq.~\eqref{eq:appendix-projected-product} by $\mathcal D_{1-\bar\lambda^n}$,
giving Eq.~\eqref{eq:Fbar-twirled-R}.

\paragraph*{Proof of Proposition~\ref{prop:twirl-bound}.}
Schur triangularization gives $\Tr(T^n)=\sum_j\lambda_j^n$. Subtracting
the two projected fidelities gives Eq.~\eqref{eq:twirl-gap}, which
vanishes at $n=1$. For a real nonnegative spectrum and $n\geq2$,
Taylor expansion of $f(x)=x^n$ at $\bar\lambda$ gives
\begin{equation}
\begin{aligned}
    f(\lambda_j)&=f(\bar\lambda)
      +f'(\bar\lambda)(\lambda_j-\bar\lambda)\\
      &\quad+\tfrac12 f''(\xi_j)(\lambda_j-\bar\lambda)^2,
\end{aligned}
\end{equation}
with $\xi_j$ between $\lambda_j$ and $\bar\lambda$. The linear terms
sum to zero. Bounding $f''$ on
$[\lambda_{\min},\lambda_{\max}]$ gives Eq.~\eqref{eq:twirl-gap-bounds}
for positive survival. By strict convexity the fidelity gap vanishes precisely
for equal eigenvalues. For $n=2$ both bounds in
Eq.~\eqref{eq:twirl-gap-bounds} equal $v_\lambda$, with $x^0=1$
also at $x=0$. Zero survival gives zero for both fidelities.
At $n=2$ and positive survival, the normalized gap is
$\tfrac13\sum_j(\lambda_j-\bar\lambda)^2$. Complex conjugate pairs
cancel the imaginary cross terms and give Eq.~\eqref{eq:twirl-gap-n2}.

\paragraph*{Proof of Corollary~\ref{cor:twirl-bound}.}
The images of opposite unit Bloch vectors under a qubit channel have
norm at most one. Half their difference is $T_{\mathcal C}\bm r$, so
$\|T_{\mathcal C}\|_{\rm op}\leq1$. Hence real eigenvalues $\mu_j$ of
$T_{\Delta_V}$ lie in $[-1,1]$, and $T=(1-p)I_3+pT_{\Delta_V}$ gives
$\lambda_j\in[1-2p,1]$. For $p\leq1/2$ the spectrum is nonnegative.
For even $n$, convexity of $x^n$ on the real line gives the inequality
for every $p$. The Bloch matrix is diagonal for Pauli faults and for
phase-covariant faults without coherent rotation. Hermitian Kraus
operators make the channel Hilbert--Schmidt self-adjoint and its
Bloch matrix real symmetric.

For finite samples in Eq.~\eqref{eq:single-shift-inference},
let $B$ and $Y$ indicate success of the background test and of both
tests, respectively. At $k_s$ estimate $R_{k_s}$ and
$z_s:=2\bar{\mathcal F}^{[1]}_{k_s}-R_{k_s}$ by the sample means
of $B$ and $2Y-B$ over $N_s$ independent trials. For ideal preparation
and measurements, Hoeffding's inequality~\cite{Hoeffding1963} and
the union bound give simultaneous absolute errors at most $\delta_s$ and
$2\delta_s$, respectively, with probability at least $1-\alpha$,
where $\delta_s=\sqrt{\ln(4n/\alpha)/(2N_s)}$ and $0<\alpha<1$.
Since $\prod_s z_s\geq0$ under the hypotheses of
Eq.~\eqref{eq:chain-of-bounds}, a lower confidence bound follows
by replacing $R_{k_s}$ and $z_s$ in Eq.~\eqref{eq:single-shift-inference}
by $\max\{0,\widehat R_{k_s}-\delta_s\}$ and
$\max\{0,|\widehat z_s|-2\delta_s\}$, respectively, with hats
denoting the sample means.

\subsection{Proof of Proposition~\ref{prop:no-return-bound}}
\label{sec:no-return-proof}

The intertwining relation gives $U_{k_s}P_{k_s}=P_{k_s+1}U_{k_s}$.
In round $s$ choose a Kraus set for the pulled-back
fault map as in Eqs.~\eqref{eq:non-splitting} and~\eqref{eq:non-splitting2}.
Conjugating by $U^{[s-1]}_{k_{\rm in}}$ gives a Kraus set
$\{L_{s,\mu}\}_{\mu\geq1}$ for $\bm\Lambda$ in the physical frame.
For $\bm\Phi$ use $K_{\mu_s}=\sqrt{q}\,L_{s,\mu_s}$ for $\mu_s\geq1$
and $K_0=\sqrt{1-q}\,I_{\mathcal H}$. Here the index $\mu_s$ refers
to the representation chosen at round $s$, and
$Q_{k_s}=I_{\mathcal H}-P_{k_s}$. For a history
$\bm\mu=(\mu_1,\ldots,\mu_n)$ in this representation,
the unprojected and projected operators can be written as
\begin{align}
    K_{\bm\mu}
      &=U_{k_n}K_{\mu_n}\cdots U_{k_1}K_{\mu_1},\\
    K^{\rm P}_{\bm\mu}
      &=U_{k_n}P_{k_n}K_{\mu_n}\cdots U_{k_1}P_{k_1}K_{\mu_1}.
\end{align}
On the input $\ket{\Psi}=V_{k_{\rm in}}\ket{\psi}$, the operators
agree for histories with $Q_{k_s}K_{\mu_s}P_{k_s}=0$ at every round.
For any other history, the second alternative,
Eq.~\eqref{eq:non-splitting2}, gives
$P_{k_s}K_{\mu_s}P_{k_s}=0$ at the first such round. Since the
state up to that round is in the WFS block, this projection annihilates
the history. Writing $\ket{\Psi_{\rm id}}=V_{k_{\rm fin}}\ket{\psi}$,
we obtain
\begin{equation}
\begin{aligned}
    \mathcal F^{[n]}_{k_{\rm in}}(\psi)
    -\mathcal F^{{\rm P}[n]}_{k_{\rm in}}(\psi)
    =\sum_{\bm\mu\ {\rm leaking}}
      \bigl|\bra{\Psi_{\rm id}}K_{\bm\mu}\ket{\Psi}\bigr|^2 .
\end{aligned}
\end{equation}
{A history first leaving the block in round $n$ has zero
overlap with $\ket{\Psi_{\rm id}}$, since
$P_{k_{\rm fin}}U_{k_n}=U_{k_n}P_{k_n}$ and
$P_{k_n}K_{\mu_n}P_{k_n}=0$. Thus the sum is bounded by the weight
of histories leaving the block in the first $n-1$ rounds.
Summing over the last Kraus index preserves this weight, which is
$1-r^{(n-1)}_{k_{\rm in}}$ by Eq.~\eqref{eq:appendix-projected-product}.
This proves Eq.~\eqref{eq:no-return-bound}.

Moreover, $\mathcal J^{[n]}_{V_{k_{\rm in}}}-\mathcal J^{{\rm P}[n]}_{V_{k_{\rm in}}}$
is completely positive, with Kraus operators
$V_{k_{\rm fin}}^\dagger K_{\bm\mu}V_{k_{\rm in}}$ for the leaking
histories. On input $I_{\rm log}/d$ its output has trace
$w^{[n]}_{k_{\rm in}}:=1-{\rm P}^{[n]}_{k_{\rm in}}(I_{\rm log}/d)
-r^{(n)}_{k_{\rm in}}$, bounded by the same weight. Applying
Eqs.~\eqref{eq:haar-avg-final} and~\eqref{inequalita} to this difference gives
\begin{equation}
\label{eq:returned-weight}
\begin{aligned}
 \frac{w^{[n]}_{k_{\rm in}}}{d+1}
 &\leq \bar{\mathcal F}^{[n]}_{k_{\rm in}}
        -\bar{\mathcal F}^{{\rm P}[n]}_{k_{\rm in}}\\
 &\leq w^{[n]}_{k_{\rm in}}\leq 1-r^{(n-1)}_{k_{\rm in}} .
\end{aligned}
\end{equation}}

For a product background, one orthogonal background factor makes
the entire tensor-product Kraus output orthogonal to the WFS block.
Frame conjugation preserves both Kraus alternatives because the
physical frames commute with $P_{k_s}$. The same history argument
therefore applies for each frame realization and, at a fixed site
$k$, for the pulses that commute with $P_k$ by
Eq.~\eqref{eq:in-place-intertwining}.

\section{Approach via the Choi--Jamio\l kowski isomorphism}
\label{sec:choi-fidelity}

We derive the closed-form expression~\eqref{eq:Fbar-closed} using the
Choi operator of the compressed map $\mathcal J^{[n]}_{V_{k_{\rm in}}}$
defined in Eq.~\eqref{eq:isometric-compression}. The derivation retains the trace term that accounts for leakage in
Eq.~\eqref{eq:haar-avg-final}.

\subsection{Entanglement fidelity and its relation to the Haar average}

For the logical input $\rho=\ket{\psi}\bra{\psi}$, the matrix-unit
expansion of $\sigma_{\mathcal C}$ gives
$\mathcal C(\rho)=d\,\Tr_1[(\rho^\top\otimes I_{\rm log})\sigma_{\mathcal C}]$,
where the transpose uses the logical basis. Consequently,
\begin{equation}
    \Tr[\rho\,\mathcal C(\rho)]
    =d\,\Tr[\sigma_{\mathcal C}(\rho^\top\otimes\rho)].
\end{equation}
Taking the partial transpose on the first factor of
Eq.~\eqref{eq:haar-pure-state} gives
\begin{equation}
    \mathbb E_{\rm H}[\rho^\top\otimes\rho]
    =\frac{I_{\rm log}\otimes I_{\rm log}+d\ket{\Omega}\bra{\Omega}}{d(d+1)}.
\end{equation}
Thus the Haar average is
$[\Tr(\sigma_{\mathcal C})+dF_e(\mathcal C)]/(d+1)$, with
$\Tr(\sigma_{\mathcal C})=\Tr[\mathcal C(I_{\rm log})]/d$.
In particular, for the transfer map this gives
\begin{equation}
\label{eq:Fbar-Fe-general}
    \bar{\mathcal F}^{[n]}_{k_{\rm in}}
    =\frac{\Tr\!\big[\mathcal J^{[n]}_{V_{k_{\rm in}}}(I_{\rm log})\big]
      +d^2 F_e\!\big(\mathcal J^{[n]}_{V_{k_{\rm in}}}\big)}{d(d+1)} .
\end{equation}
The first trace is $d[1-{\rm P}^{[n]}_{k_{\rm in}}(I_{\rm log}/d)]$
by the trace-deficit formula~\eqref{tracedeficit} applied to the maximally
mixed logical input. This recovers the survival term of
Eq.~\eqref{eq:haar-avg-final}. Under the no-leakage condition, the
compressed map is trace preserving and the result reduces to
\begin{equation}
\label{eq:Fbar-Fe}
    \bar{\mathcal F}^{[n]}_{k_{\rm in}}
    =\frac{d\,F_e\!\big(\mathcal J^{[n]}_{V_{k_{\rm in}}}\big)+1}{d+1}.
\end{equation}
For $d=2$,
\begin{equation}
\label{eq:Fbar-Fe-d2}
    \bar{\mathcal F}^{[n]}_{k_{\rm in}}
    =\frac{2F_e\!\big(\mathcal J^{[n]}_{V_{k_{\rm in}}}\big)+1}{3}.
\end{equation}

\subsection{Choi state of the compressed depolarizing map}

For trace-preserving faulty rounds, the derivation below uses the
common depolarizing map $\mathcal D_\epsilon$ at every visited
site. For $L>1$ and $q\epsilon>0$ this is the frame average
in Eq.~\eqref{eq:twirled-depol}. Indeed, an untwirled
$\bm{\Lambda}_\kappa=\mathcal D_\epsilon$ would imply $R_\kappa=1$
and $\Phi_V=\mathcal D_{q\epsilon}$ by Eqs.~\eqref{eq:PhiV-def}
and~\eqref{eq:Phik-exact}. The background channel then multiplies
each Pauli string of weight $w>0$ by $(1-q\epsilon)^w$, so its
only invariant state is maximally mixed. This is incompatible
with unit survival of the pure background.
The composition of $m$ such maps is
\begin{equation}
    \mathcal D_\epsilon^m(X)
    =(1-\epsilon)^mX
    +[1-(1-\epsilon)^m]\Tr(X)\frac{I_{\rm log}}{2}.
\end{equation}
Here $d=2$. Applying the composition to one half of
$\ket{\Omega}=(\ket{00}+\ket{11})/\sqrt{2}$ gives the Choi state
\begin{equation}
    \sigma_{\mathcal D_\epsilon^m}
    =(1-\epsilon)^m\ket{\Omega}\bra{\Omega}
    +[1-(1-\epsilon)^m]\frac{I_{\rm log}\otimes I_{\rm log}}{4},
\end{equation}
because complete depolarization on one copy of $\ket{\Omega}$ gives
$I_{\rm log}\otimes I_{\rm log}/4$. The entanglement fidelity is
\begin{equation}
\label{eq:Fe-Lambda-m}
    F_e(\mathcal D_\epsilon^m)
    =\frac14+\frac34(1-\epsilon)^m.
\end{equation}

\subsection{\texorpdfstring{$q$}{q}-expansion of the entanglement fidelity}

With common fault probability $q$, the independently twirled sector
in Eq.~\eqref{eq:Jn-m-hom} is
$\E_{\bm C}[\mathcal J^{[n|m;\,\bm C]}_{V_{k_{\rm in}}}]
 =\binom{n}{m}\mathcal D_\epsilon^m$.
For fixed frames $\bm C$, the full map
$\mathcal J^{[n;\,\bm C]}_{V_{k_{\rm in}}}$ is the $q$-weighted sum of the
framed sectors, as in Eq.~\eqref{eq:Jn-qv} for the untwirled map.
Since $F_e$ is linear in the map, averaging the $q$-expansion gives
\begin{align}
    F_e\!\left(\E_{\bm C}[\mathcal J^{[n;\,\bm C]}_{V_{k_{\rm in}}}]\right)
    &=\sum_{m=0}^{n}\binom{n}{m}q^m(1-q)^{n-m}
      F_e(\mathcal D_\epsilon^m) \nonumber\\
    &=\frac14\sum_{m=0}^{n}\binom{n}{m}q^m(1-q)^{n-m} \nonumber \\
      &+\frac34\sum_{m=0}^{n}\binom{n}{m}
         [q(1-\epsilon)]^m(1-q)^{n-m} \nonumber\\
    &=\frac14+\frac34(1-q\epsilon)^n .
\label{eq:Fe-final}
\end{align}

\subsection{Recovery of the closed-form fidelity}

Applying Eq.~\eqref{eq:Fbar-Fe-d2} to the frame-averaged map in
Eq.~\eqref{eq:Fe-final} gives the Haar- and frame-averaged fidelity
\begin{equation}
\label{eq:Fbar-closed-choi}
    \bar{\mathcal F}_n
    =\frac{1+(1-q\epsilon)^n}{2},
\end{equation}
in agreement with Eq.~\eqref{eq:Fbar-closed}.

For common $q$, $t$ and $\epsilon$, the same calculation applies
to the projected protocol when each compressed faulty round is
$t\mathcal D_\epsilon$ directly or after averaging independent frames,
as in Eq.~\eqref{eq:twirled-depol-general}. Projection allows the
compressed rounds to compose, with full round
$(1-q)\mathcal I_{\rm log}+qt\mathcal D_\epsilon$ in either case.
The $m$-fold faulty-round map is $t^m\mathcal D_\epsilon^m$, so
$\Tr[t^m\mathcal D_\epsilon^m(I_{\rm log})]=2t^m$ and
$F_e(t^m\mathcal D_\epsilon^m)=t^m[1+3(1-\epsilon)^m]/4$.
For $m=0$ the map is the identity. The Haar-average weight of a
single $m$-fault history is then $t^m[1+(1-\epsilon)^m]/2$. Summing
the sectors in the twirled protocol gives the projected fidelity
averaged over logical inputs and frames,
\begin{equation}
    \bar{\mathcal F}^{{\rm P}[n]}_{k_{\rm in},{\rm twirl}}
    =\frac12\left\{[1-q(1-t)]^n
       +\big[1-q\big(1-t(1-\epsilon)\big)\big]^n\right\}.
\end{equation}
This is Eq.~\eqref{eq:Fbar-closed-leakage}. The same expression is the
Haar-only projected fidelity when the untwirled maps are already
$t\mathcal D_\epsilon$. In either protocol it equals the unprojected
fidelity when leaked population cannot return to the well-formed block.

\section{Globally controlled qubit array}
\label{sec:example-global}

In the notation of Sec.~\ref{sec:model}, suppose that a single unitary
$U$ intertwines the isometries on a set $\mathcal A$ of starting sites,
\begin{equation}
\label{eq:ideal-transfer-uniform}
    U V_k=V_{k+1}\qquad(k\in\mathcal A).
\end{equation}
If every $k$ between $k_{\rm in}$ and $k_{\rm fin}-1$ lies in $\mathcal A$,
one can take $U_k=U$ on the transfer path. Then
$U^{[n]}_{k_{\rm in}}=U^n$ for $n=k_{\rm fin}-k_{\rm in}$.
A common unitary exists precisely when the Gram matrices are invariant
under simultaneous shifts of both sites,
\begin{equation}
\label{eq:shift-covariant-gram}
    V_j^\dagger V_k = V_{j+1}^\dagger V_{k+1},
    \qquad j,k\in\mathcal A.
\end{equation}
Necessity follows from unitarity. Conversely, Eq.~\eqref{eq:shift-covariant-gram}
ensures that $\sum_{k\in\mathcal A}V_k\ket{\psi_k}
\mapsto \sum_{k\in\mathcal A}V_{k+1}\ket{\psi_k}$ preserves inner
products. It is thus well defined on the span of the starting blocks
and extends to a unitary on $\mathcal H$. If the starting blocks
are mutually orthogonal and the shifted blocks are mutually orthogonal,
Eq.~\eqref{eq:shift-covariant-gram} holds automatically. The blocks
in the example below overlap.

We consider a quantum chain consisting of $L$ qubits, each belonging to one
species $\chi \in \mathcal{S} = \{A, B\}$, arranged in a repeating
$ABAB\cdots$ pattern. The qubits interact via the always-on Ising coupling
$(\hbar\zeta/2)\sum_{\langle i,j\rangle}\sigma^z_i\sigma^z_j$
in the convention of Ref.~\cite{menta2024globally}. External controls
drive each species according to
\begin{equation}
\label{eq:H-drive}
    H_{\rm drive}(t)
    = \sum_{\chi \in \mathcal{S}}\;\sum_{i \in \chi}
    \hbar\,\Omega_\chi(t)\sin\!\bigl[\omega_{{\rm d},\chi}\,t
    + \phi_\chi(t)\bigr]\,\sigma^y_i.
\end{equation}
Let $\omega_i$ be the bare transition frequency at site $i$. We assume
$\omega_i-\omega_{{\rm d},\chi(i)}=\zeta\deg(i)$, where $\deg(i)$ is the
number of existing neighbours. This includes the tuning at the open
ends. The detunings cancel the one-site terms obtained by writing
$\sigma_i^z=2\ket{e_i}\bra{e_i}-I_i$ in the Ising interaction.
Within the rotating-wave approximation, the effective Hamiltonian in
the rotating frame is, up to a scalar offset,
\begin{align}
\label{eq:H-eff}
    H_{\rm eff}(t)
    &= \sum_{\chi \in \mathcal{S}}\;\sum_{i \in \chi}
    \frac{\hbar\,\Omega_\chi(t)}{2}
    \Bigl[e^{i\phi_\chi(t)}\ket{g_i}\bra{e_i} + \mathrm{h.c.}\Bigr] \\
    &+ \sum_{\langle i,j\rangle}
    2\hbar\zeta\,\ket{e_i e_j}\bra{e_i e_j}. \nonumber
\end{align}
Here $\ket{g_i} := (0,1)^{\intercal}$ and $\ket{e_i} := (1,0)^{\intercal}$
denote the local ground and excited states of the $i$-th qubit. The first
term governs the driven dynamics through the classical control parameters
$\{\Omega_\chi(t),\phi_\chi(t)\}$, representing the Rabi frequency and
phase, respectively. A transition at a site with an excited neighbour
is shifted from resonance by at least $2|\zeta|$. For nonoverlapping resonant pulses of constant phase
with negligible spectral weight at detunings $2\zeta$ and $4\zeta$,
$|\zeta|\gg|\Omega_\chi|$ ensures that these transitions
are suppressed by the dynamical blockade~\cite{riccardi2026}.

We analyse coherent transfer along the $AB$-periodic chain from
$k_{\rm in}$ (Alice's end) to $k_{\rm fin}$ (Bob's end), as depicted
in Fig.~\ref{fig:spin-channel}. The admissible positions are
$3\leq k_{\rm in}<k_{\rm fin}\leq L-2$. When the interface is at
site $k$, the logical basis states $\ket{0}$ and $\ket{1}$ correspond
to $\ket{g_k}$ and $\ket{e_k}$ of the interface qubit, respectively. Thus
\begin{equation}
    \ket{\psi}_k=\alpha\ket{g_k}+\beta\ket{e_k},
    \qquad |\alpha|^2+|\beta|^2=1.
\end{equation}
The encoding $V_k$ takes the well-formed form of
Eq.~\eqref{eq:well-formed-pure}, written in lattice order
\cite{cesa2023, menta2024globally, cioni2024conveyorbelt, menta2025building}
as
\begin{equation}
\label{eq:coding}
    V_k\ket{\psi}=\ket{\Psi(\psi); k}
    =\ket{L^{(k)}}\otimes\ket{\psi}_k\otimes\ket{R^{(k)}}.
\end{equation}
The background state is $\ket{B^{(k)}}=\ket{L^{(k)}}\otimes
\ket{R^{(k)}}$. The left domain is the N\'eel state
\begin{equation}
\label{eq:neel-def}
    \ket{L^{(k)}}=\bigotimes_{i=1}^{k-1}\ket{\beta_i^{(k)}}_i,
    \qquad
    \beta_i^{(k)} =
    \begin{cases}
        e, & k-i \text{ even},\\
        g, & k-i \text{ odd},
    \end{cases}
\end{equation}
and the right domain is the ferromagnetic all-ground state
\begin{equation}
\label{eq:ferro-def}
    \ket{R^{(k)}}=\bigotimes_{i=k+1}^{L}\ket{g_i}.
\end{equation}
Thus the background labels $\beta_i^{(k)}$ are $g$ for all $i>k$.
With the convention of Eq.~\eqref{eq:neel-def}, which follows
Ref.~\cite{cesa2023}, the site $k-1$ adjacent to the interface is
in its ground state. The well-formed state with the interface qubit in
$\ket{e_k}$ therefore has no adjacent excitations and has zero
interaction-energy shift in Eq.~\eqref{eq:H-eff}. The number of excited
background qubits is
\begin{equation}
\label{eq:ne-of-k}
    n_e(k)=\left\lfloor\frac{k-1}{2}\right\rfloor .
\end{equation}
For amplitude damping, the position dependence of the background
survival in Eq.~\eqref{defRk} is $R_k=(1-p\gamma)^{n_e(k)}$.
Along the transfer path, round $s$ uses $k_s=k_{\rm in}+s-1$
and survival factor $R_{k_s}$. This gives the position dependence in
Eqs.~\eqref{eq:Fbar-inhomogeneous} and~\eqref{eq:Fbar-untwirled}.

The well-formed blocks overlap. Direct substitution into
Eq.~\eqref{eq:coding} gives
\begin{equation}
\label{eq:boundary-overlap}
    V_k\ket{1}=V_{k+2}\ket{0},
\end{equation}
when both positions are in the chain. Among positions at least two,
this accounts for all coincidences between basis strings
associated with distinct interface positions. In particular, for $j,k\geq2$,
\begin{equation}
    V_j^\dagger V_k
    =\delta_{jk} I_{\rm log}+\delta_{j,k+2}\ket{0}\bra{1}
      +\delta_{j,k-2}\ket{1}\bra{0}.
\end{equation}
Since this depends only on $j-k$, it satisfies
Eq.~\eqref{eq:shift-covariant-gram} on starting sites whose shifted
positions are in the chain. The equality $V_1\ket{0}=V_2\ket{0}$
breaks this covariance at the left end.

The shift from $k$ to $k+1$ is implemented using global $\pi$ pulses
$\Pi_\chi$ acting on all sites of species $\chi$, generated by
$H_{\rm eff}(t)$ in Eq.~\eqref{eq:H-eff}. For the species $\chi(k)$ at the
current interface, the bare pulse sequence is $U_{\chi(k)}$, with
\begin{equation}
\label{eq:U-shift}
    U_A=\Pi_B\,\Pi_A\,\Pi_B,
    \qquad U_B=\Pi_A\,\Pi_B\,\Pi_A.
\end{equation}
The two sequences alternate along the $AB$-periodic chain. At the level
of the ideal basis-state flips, each sequence is an involution.
For ideal blockade-conditioned flips, $\Pi_\chi$ flips a site of
species $\chi$ when all its existing neighbours are in $\ket g$.
At an open endpoint this condition involves only its one neighbour. Checking the
computational-basis populations gives
$U_{\chi(k)}V_k\ket{0}\propto V_{k+1}\ket{0}$ and
$U_{\chi(k)}V_k\ket{1}\propto V_{k+1}\ket{1}$ for $3\leq k\leq L-3$.
The bare sequences fail at $k=2$ and $k=L-2$, so we use the starting
sites $\mathcal A=\{3,\ldots,L-3\}$. For ideal resonant pulses with zero
drive phases, the first pulse makes one fewer flip in the $\ket e$
branch than in the $\ket g$ branch, the second makes one more, and the
third makes the same number. Each flip then contributes the same
factor $-i$, so the two branches acquire a common phase. For constant phases $\phi_1,\phi_2,\phi_3$ in pulse order,
Eq.~\eqref{eq:H-eff} gives the relative phase
$\phi_1+\phi_2-2\phi_3$ of the $\ket e$ branch. In
Eq.~\eqref{eq:ideal-transfer} we absorb the common phase in $U_k$
and include the logical phase correction when needed.
At finite $|\zeta/\Omega_\chi|$ and beyond the rotating-wave
approximation, the physical shift satisfies the ideal intertwining
relation only approximately.

\twocolumngrid
\bibliography{biblio}
\end{document}